\documentclass[
    aps,
    pre,
    reprint,
    amsmath,
    amssymb
]{revtex4-2}

\usepackage{graphicx}
\usepackage{multirow}
\usepackage{array}
\usepackage{makecell}

\usepackage[
    colorlinks=true,
    linkcolor=blue,
    citecolor=blue,
    urlcolor=blue
]{hyperref}

\newcolumntype{C}[1]{>{\centering\arraybackslash}p{#1}}

\begin{document}

\title{Disorder-induced long-range correlations in wet active matter}

\author{Tanmoy Chakraborty}
\email{tanmoy.statphys@gmail.com}

\author{Yariv Kafri}
\email{kafri@technion.ac.il}

\affiliation{Department of Physics,
Technion-- Israel Institute of Technology,
Haifa 320003, Israel}
\date{\today}

\begin{abstract}
Disordered environments can generate long-ranged density correlations in active matter, even in dilute systems without direct particle interactions. We investigate how these correlations are modified when active particles are coupled to a surrounding fluid. Pinned obstacles rectify swimmer motion and transfer momentum to the fluid, producing random flows whose character changes from viscosity-dominated at short distances to drag-dominated at large distances. Despite this drag, incompressibility preserves long-ranged velocity correlations. We find that the resulting fluid motion mixes the swimmers and suppresses disorder-induced density fluctuations. In three dimensions, hydrodynamic interactions change the strength, but not the leading spatial decay, of the density correlations. In two dimensions, their effect grows with distance and requires a renormalization-group treatment, which predicts a logarithmic suppression of long-wavelength density fluctuations. Our results reveal how fluid-mediated transport qualitatively reshapes the response of active matter to disordered environments.
\end{abstract}
\maketitle
\section{Introduction}

The response of active matter to external potentials provides a striking illustration of how nonequilibrium systems can depart from their equilibrium counterparts
\cite{Tailleur_EPL_2009, Elgeti_epl_2009, Elgeti_epl_2013, Bechinger_RMP_2016, Takatori_2016, Zeitz_2017, Bertrand_PRL_2018, Chaudhuri_JSM_2021, Zhao_NatPhys_2026,kafri_arxiv_2026, morin2017distortion, toner2018hydrodynamic, chardac2021emergence, duan2021breakdown, malakar2020steady, smith2022exact, basu2020exact, Santra2021, hennes2014self, schmidt2021non, DharPRE2019, woillez2020active}. In equilibrium, the response to a localized potential is typically controlled by a finite correlation length. Active systems, by contrast, can exhibit nonlocal responses extending far beyond the region in which the perturbation is applied. A classic example was provided by Galajda \textit{et al.} \cite{Galajda_JOB_2007}, who demonstrated that asymmetric V-shaped obstacles can rectify bacterial motion and generate unequal steady-state accumulation on their two sides. More generally, asymmetric obstacles can act as local ratchets for active particles
\cite{Galajda_JOB_2007, Tailleur_EPL_2009, Leonardo_PNAS_2010, Sokolov_PNAS_2010,
Reichhardt_ratchet_2017, metzger2026revisiting, metzger2026revisitingE}. Consequently, the steady-state density of active particles need not be a local function of the applied potential
\cite{Granek_RMP_2024, Woillez_JSM_2020}, and even a single asymmetric potential can generate particle currents and algebraically decaying density modulations
\cite{baek2018generic, Granek_2020, Granek_RMP_2024}.

Such long-ranged responses have important consequences in disordered environments. In scalar active matter, where the density is the only hydrodynamic field, quenched bulk disorder can generate scale-free density correlations even for noninteracting particles \cite{Ro_PRL_2021}. In interacting systems, bulk disorder also modifies the stability of motility-induced phase separation (MIPS), raising the lower critical dimension to $d_c=4$,  in contrast to $d_c=2$ for equilibrium phase separation subject to disorder \cite{Imbrie_PRL_1984, Bricmont_PRL_1987}. Disorder localized at a boundary likewise generates scale-free correlations extending into the bulk and destroys MIPS below $d_c=3$
\cite{Ben_Dor_PRE_2022}. These results were obtained for ``dry’’ active systems, in which momentum is not transported by a surrounding fluid; see Ref.~\cite{Granek_RMP_2024} for a review.

The corresponding problem in ``wet'' active matter is less explored.
Recently, the response to a localized perturbation was studied for a dilute
suspension of swimmers in a three-dimensional Stokesian fluid
\cite{Pirey_PRX_2024}. Within a mean-field description, a qualitative
distinction arises between fixed and freely moving obstacles. A fixed
obstacle exchanges momentum with an external support and can therefore
transmit a net monopolar force to the fluid, generating a far-field
Stokeslet. Coupling this flow to the swimmer density produces an
algebraically decaying density perturbation with a nonuniversal exponent
and nontrivial angular dependence. A freely moving obstacle, by contrast,
is force-free as a whole, so its monopolar contribution vanishes, and its
leading far-field forcing is dipolar. In that case, the asymptotic density
decay remains that of the corresponding dry problem.

\begin{figure*}
\centering
\includegraphics[width=0.65\linewidth]{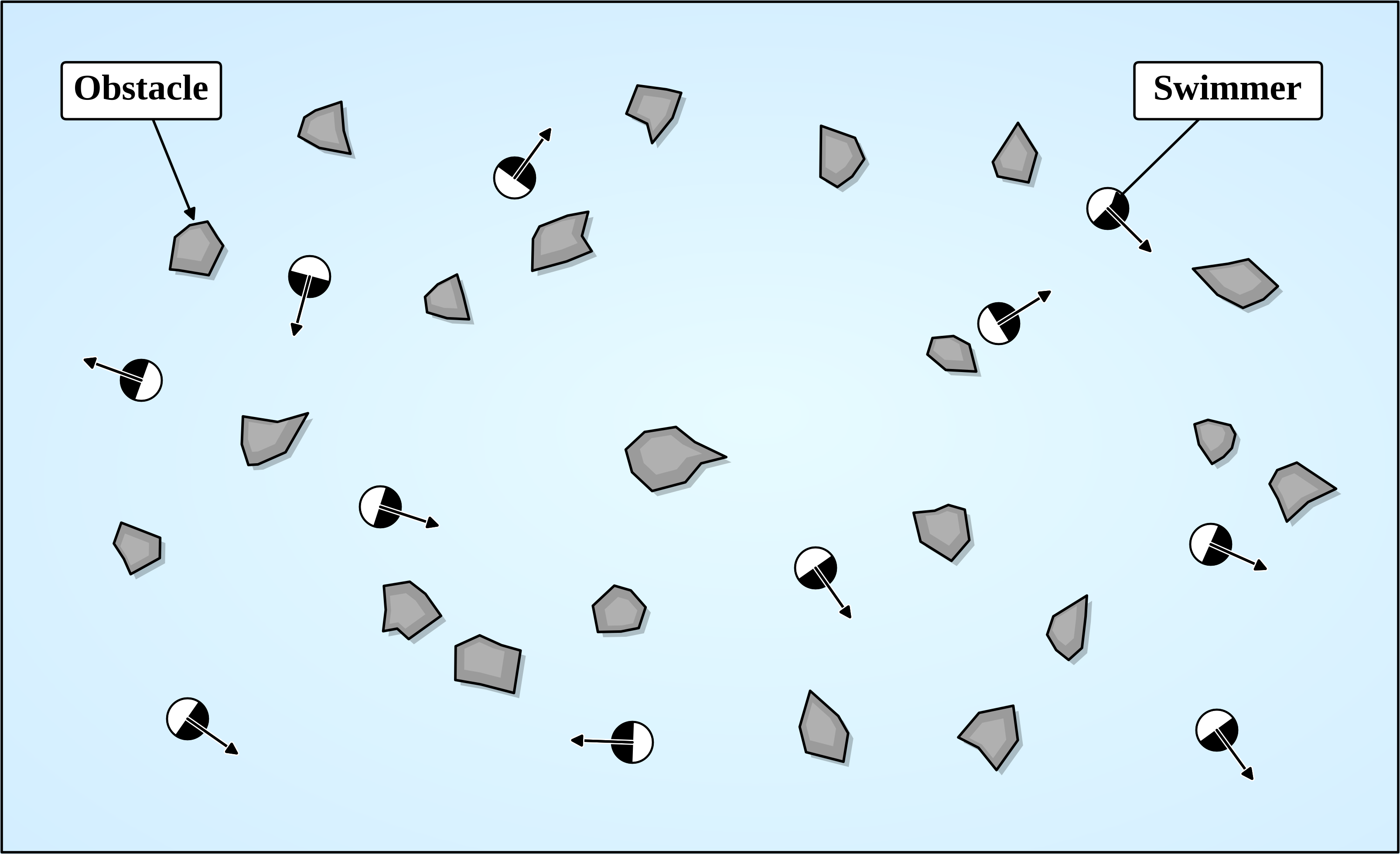}
\caption{Schematic representation of the two-dimensional model. Active
swimmers move through a fluid containing randomly distributed pinned
obstacles.}
\label{fig:illustration_model}
\end{figure*}

Here we ask how these ideas are modified when the perturbation is not a single obstacle but a quenched disordered medium. We consider a dilute suspension of active swimmers immersed in an incompressible Stokesian fluid containing randomly distributed pinned obstacles, in both $d=2$ and $d=3$. We work within a coarse-grained mean-field description in which the microscopic active dynamics and swimmer-scale fluctuations are averaged over, producing an effective drift-diffusion equation for the swimmer density, while the spatially quenched disorder generated by the pinned obstacles is retained explicitly. Direct swimmer-swimmer contact interactions are neglected, although the swimmers remain coupled through the fluid-mediated flow. A schematic of the two-dimensional system is shown in Fig.~\ref{fig:illustration_model}. At coarse-grained scales, our model belongs to the class of random walkers advected by quenched random velocity fields, previously studied in \cite{Forster_1977, Derrida_Luck_1983, Luck_1983, Aronovitz_PRA_1984, Fisher_1984}. Those studies focused primarily on dynamical properties and did not characterize the steady-state two-point density correlations, which are the main focus of the present work.

The pinned obstacles exchange momentum with an external environment. At the coarse-grained level, they therefore act as a quenched random source of monopolar forcing for the fluid. 
Obstacles also produce a mean drag on the fluid so that the large-scale velocity field obeys a Brinkman rather than a pure Stokes equation. The competition between viscous stresses and drag introduces the hydrodynamic crossover length,
\begin{equation}
\nu = \sqrt{\frac{\eta}{\gamma}},
\label{eq:crossnu}
\end{equation}
where $\eta$ is the fluid viscosity and $\gamma$ is the mean drag coefficient\footnote{In $d=2$, the drag may alternatively be interpreted as arising partly from a substrate supporting the sample.}.
We use the terms ``wet'' and ``dry'' as shorthand for the Stokes-dominated and friction-dominated regimes of the Brinkman response, respectively: for $r\ll\nu$, viscous stresses dominate, and the flow is effectively Stokesian, whereas for $r\gg\nu$, friction dominates over viscous stresses, although incompressibility still constrains the flow.

\begin{table*}[t]
\centering
\renewcommand{\arraystretch}{2.2}
\setlength{\tabcolsep}{7pt}

\resizebox{\textwidth}{!}{%
\begin{tabular}{|c|cc|cc|c|cc|}
\hline
\multirow{3}{*}{$d$}
&
\multicolumn{4}{c|}{\textbf{Fluid-velocity correlations}}
&
\multicolumn{3}{c|}{\textbf{Swimmer-density correlations}}
\\
\cline{2-8}
&
\multicolumn{2}{c|}{$C_{\alpha\alpha}^{(v)}(\mathbf r)$}
&
\multicolumn{2}{c|}{$C_{\alpha\beta}^{(v)}(\mathbf r),\ \alpha\neq\beta$}
&
\multirow{2}{*}{$C_1^{(\rho)}(\mathbf r)$}
&
\multicolumn{2}{c|}{$C_2^{(\rho)}(\mathbf r)$}
\\
\cline{2-5}
\cline{7-8}
&
Wet ($r\ll\nu$)
&
Dry ($r\gg\nu$)
&
Wet ($r\ll\nu$)
&
Dry ($r\gg\nu$)
&
&
Wet ($r\ll\nu$)
&
Dry ($r\gg\nu$)
\\
\hline
$2$
&
$\displaystyle
\frac{1}{2}
+
\left(
\frac{3}{8}-\frac{1}{4}\frac{r_\alpha^2}{r^2}
\right)
\frac{r^2}{\nu^2}
\ln\left(\frac{r}{\nu}\right)
$
&
$\displaystyle
\frac{1}{r^2}
\left(\frac{2r_\alpha^2}{r^2}-1\right)
$
&
$\displaystyle
\frac{1}{4}\frac{r_\alpha r_\beta}{\nu^2}
\ln\left(\frac{\nu}{r}\right)
$
&
$\displaystyle
\frac{1}{r^2}
\frac{r_\alpha r_\beta}{r^2}
$
&
$\displaystyle
\ln\left(\frac{L}{r}\right)
$
&
$\displaystyle
-1-\frac{r^2}{2\nu^2}
\ln\left(\frac{r}{2\nu}\right)
$
&
$\displaystyle
-\ln\left(\frac{L}{r}\right)
\ln\left(\frac{Lr}{\nu^2}\right)
$
\\
\hline
$3$
&
$\displaystyle
\frac{1}{3}
-
\frac{r}{8\nu}
\left(
3-\frac{r_\alpha^2}{r^2}
\right)
$
&
$\displaystyle
\frac{1}{r^3}
\left(
\frac{3r_\alpha^2}{r^2}-1
\right)
$
&
$\displaystyle
\frac{r_\alpha r_\beta}{r}
$
&
$\displaystyle
\frac{1}{r^3}
\frac{3r_\alpha r_\beta}{r^2}
$
&
$\displaystyle
\frac{1}{r}
$
&
$\displaystyle
\frac{\pi r}{4\nu}-1
$
&
$\displaystyle
-\frac{1}{r}
$
\\
\hline
\end{tabular}%
}

\caption{Leading spatial dependence of the fluid-velocity and
swimmer-density correlation functions in two and three dimensions.
The crossover length $\nu$ separates the wet ($r\ll\nu$) and dry
($r\gg\nu$) regimes. Only the leading dependence on separation and
angular structure is shown; overall amplitudes and dimensional
prefactors are omitted for clarity.}
\label{tab:combined_summary}
\end{table*}

Our first result concerns the spatial correlations of the fluid velocity generated by quenched random forcing. These correlations exhibit a characteristic tensorial structure whose spatial dependence changes between the wet and dry limits. In the wet limit, the leading spatial variation scales as \(r\) in \(d=3\) and as \(r^2\ln(r/\nu)\) in \(d=2\). When drag dominates over viscous stresses,  the correlations between the $\alpha$ and $\beta$ components of the fluid velocity remain algebraic rather than becoming short-ranged:
\[
C_{\alpha\beta}^{(v)}(\mathbf r)\sim r^{-d}.
\]
These long-ranged tails arise from the nonanalytic transverse projector imposed by fluid incompressibility.

We next determine how the resulting random flow modifies the swimmer-density correlations. Because the flow is incompressible, advection cannot generate a density perturbation from a homogeneous state at first order in the disorder strength.  The leading density response therefore arises directly from the obstacle-induced drift. Consequently, the leading-order contribution to the density structure factor, $S_1^{(\rho)}(q)$, coincides with the dry-disorder result \cite{Ro_PRL_2021}:
\[
S_1^{(\rho)}(q)\sim q^{-2},
\]
where $q$ is the wavenumber.
In real space, the corresponding correlation scales as \(1/r\) in \(d=3\) and varies logarithmically as \(\ln(L/r)\) in \(d=2\), where \(L\) is the system size. Fluid advection enters at the next nonvanishing order and produces a negative correction, \(S_2^{(\rho)}(q)<0\), thereby suppressing disorder-induced density fluctuations. In the Stokes-dominated regime, this correction scales as \(q^{-4}\); its leading separation-dependent contribution in real space scales as \(r\) in \(d=3\) and as \(r^2\ln(r/\nu)\) in \(d=2\).

At distances larger than \(\nu\), the effect of advection differs qualitatively between two and three dimensions. In \(d=3\), the hydrodynamic correction scales as \(q^{-2}\), or equivalently as \(1/r\) in real space. Hydrodynamics therefore changes the amplitude of the large-distance density correlations without altering their dry-disorder exponent. In \(d=2\), by contrast, advection is marginal relative to diffusion, and fixed-order perturbation theory gives
\[
S_2^{(\rho)}(q)\sim \frac{\ln(q\nu)}{q^2}.
\]
Because this negative correction grows logarithmically relative to \(S_1^{(\rho)}\) as \(q\to0\), it signals the breakdown of fixed-order perturbation theory rather than a distinct asymptotic power law.

The functional forms of the perturbative results are summarized in Table~\ref{tab:combined_summary}, where \(C_1^{(\rho)}\) denotes the leading disorder-induced density correlation and \(C_2^{(\rho)}\) the leading hydrodynamic correction. These quantities are defined systematically in Sec.~\ref{sec:density_correlation}. To determine the asymptotic behavior in \(d=2\), we resum the logarithmically enhanced contributions using a momentum-shell renormalization-group (RG) analysis. In addition to the marginal advective coupling, the leading \(q^{-2}\) density fluctuations render the coupling between density fluctuations and the disorder forcing marginal. Accounting for these effects gives
\[
S_R^{(\rho)}(q)\sim
\frac{1}{q^2\sqrt{-\ln(q\nu)}}
\]
at small wavevectors. Thus, hydrodynamic advection produces a logarithmic suppression of the structure factor relative to the formal leading-order dry prediction. In a finite system, the corresponding real-space correlation behaves as
\[
C_R^{(\rho)}(r)\propto
\sqrt{\ln(L/\nu)}-\sqrt{\ln(r/\nu)}
\]
for \(l_{\rm adv}\ll r\ll L\), where \(l_{\rm adv}\) is defined in Eq.~\eqref{l_adv}.

The paper is organized as follows. In Sec.~\ref{model_section}, we introduce the model and present the coarse-grained governing equations. We then calculate the steady-state fluid-velocity and swimmer-density correlations in Secs.~\ref{sec:velocity_correlation} and \ref{sec:density_correlation}, respectively. In Sec.~\ref{sec:RG}, we examine the self-consistency of the density-correlation results and use an RG analysis to characterize the large-scale density correlations in two dimensions. Finally, we conclude in Sec.~\ref{sec:summary}.

\section{Model and coarse-grained description}\label{model_section}

We consider a dilute suspension of active swimmers with mean density \(\rho_0\), moving through a disordered porous medium in a \(d\)-dimensional incompressible fluid of viscosity \(\eta\) at low Reynolds number. The swimmers are
characterized by a persistence length $l_p$ and a persistence time $\tau$.
We work on length scales large compared with $l_p$ and on times long compared
with $\tau$. On these scales, the microscopic active dynamics is averaged
over and the swimmer density is represented by a smooth coarse-grained field
$\rho(\mathbf r,t)$. Direct swimmer-swimmer contact interactions are
neglected, although the swimmers remain coupled through the surrounding
fluid. The spatially quenched disorder generated by the pinned obstacles is
retained explicitly.

Following the mean-field approach of Ref.~\cite{Pirey_PRX_2024}, the
active-noise-averaged swimmer dynamics is described by diffusion with
effective diffusivity $D=l_p^2/(d\tau)$, advection by the fluid velocity
$\mathbf v$, and a quenched force density generated by the obstacles:
\begin{equation}
\label{drift-diffusion_equation_intro}
\frac{\partial \rho}{\partial t}
=
D\nabla^2\rho
-
\nabla\cdot\left(\rho\mathbf v\right)
-
\mu\nabla\cdot\mathbf F^{(o,s)}.
\end{equation}
Here $\mathbf F^{(o,s)}(\mathbf r)$ is the coarse-grained force density
exerted by the obstacles ($o$) on the swimmers ($s$). The coefficient $\mu$
is defined such that $\mu\mathbf F^{(o,s)}$ has the dimensions of a
particle-number current.

In the present mean-field treatment,
$\mathbf F^{(o,s)}(\mathbf r)$ is regarded as a prescribed stationary
quenched force density determined by the mean swimmer state for a given
realization of the disorder. Feedback of the fluctuating density
$\delta\rho(\mathbf r,t)=\rho(\mathbf r,t)-\rho_0$ onto this force density is
neglected. The dependence of $\mathbf F^{(o,s)}$ on the mean swimmer density,
activity, and microscopic properties of the obstacles is therefore absorbed
into its statistical distribution, and in particular into the disorder
amplitudes introduced below. Notably, density fluctuations do not qualitatively alter the results in dimensions greater than two. Their role in two dimensions is briefly discussed in Sec.~\ref{sec:RG}.

We model the disorder as a random distribution of pinned obstacles, whose
direct effect on the swimmers may be represented on coarse-grained scales
by short-ranged quenched potentials. A generic local
realization of the disorder lacks inversion symmetry. Interactions of the
active swimmers with such locally asymmetric configurations can therefore
generate a nonzero ratchet-like force density even after averaging over the
microscopic active noise. Thus, although the swimmer dynamics is diffusive
on sufficiently large scales, activity remains encoded in the quenched
field $\mathbf F^{(o,s)}(\mathbf r)$.

The same swimmer-obstacle interactions also transfer momentum to the
surrounding fluid. At the coarse-grained level, the incompressible fluid
velocity is described by the Brinkman equation \cite{Brinkman1949},
\begin{eqnarray}
\label{flow_eq_real_intro}
\eta\nabla^2\mathbf v
-
\gamma\mathbf v
-
\nabla p
&=&
-\mathbf F^{(\mathrm{tot})}_{fl},
\\
\nabla\cdot\mathbf v
&=&
0.
\label{incompressibility_intro}
\end{eqnarray}
Here $p$ is the pressure and $\mathbf F^{(\mathrm{tot})}_{fl}$ denotes the
quenched, velocity-independent coarse-grained force density exerted on the
fluid by the swimmers and the obstacles. The spatially averaged
velocity-dependent obstacle-fluid force is represented separately by the
Brinkman drag term $-\gamma\mathbf v$. The coefficient $\gamma$ is the spatially averaged drag
exerted by the disordered medium on the fluid. It introduces the hydrodynamic crossover length $\nu$, defined in Eq.~\eqref{eq:crossnu}. 

More generally, the obstacle-induced drag can fluctuate in space,
\begin{equation}
\gamma(\mathbf r)=\gamma+\delta\gamma(\mathbf r),
\end{equation}
where $\delta\gamma(\mathbf r)$ is quenched. As shown in
Appendix~\ref{sec:friction_scaling}, the fluctuating contribution is
subdominant to the uniform drag at sufficiently large length scales and can
therefore be neglected to leading order.

We now relate the force density driving the fluid to the forces associated
with the pinned obstacles. Throughout, $\mathbf F^{(a,b)}$ denotes the
coarse-grained force density exerted by subsystem $a$ on subsystem $b$.
The total force density exerted on the fluid is
\begin{equation}
\label{Ftot_fluid_decomposition}
\mathbf F^{(\mathrm{tot})}_{fl}
=
\mathbf F^{(s,f)}
+
\mathbf F^{(o,f)},
\end{equation}
where $\mathbf F^{(s,f)}$ and $\mathbf F^{(o,f)}$ are the force densities
exerted on the fluid by the swimmers and the obstacles, respectively. The
field $\mathbf F^{(o,f)}$ denotes the quenched, velocity-independent part
of the obstacle-fluid force density. 

Because the obstacles are pinned, the external support must balance the
forces acting on them. We define $\mathbf F^{(\mathrm{ext})}$ as the
corresponding quenched, velocity-independent component of the external
support force. Its force balance is therefore
\begin{equation}
\mathbf F^{(\mathrm{ext})}
+
\mathbf F^{(s,o)}
+
\mathbf F^{(f,o)}
=
0,
\end{equation}
where $\mathbf F^{(f,o)}$ denotes only the velocity-independent part of the
fluid force on the obstacles.
Using Newton's third law,
\begin{equation}
\mathbf F^{(s,o)}
=
-\mathbf F^{(o,s)},
\qquad
\mathbf F^{(f,o)}
=
-\mathbf F^{(o,f)},
\end{equation}
we obtain
\begin{equation}
\label{Fext_balance}
\mathbf F^{(\mathrm{ext})}
=
\mathbf F^{(o,s)}
+
\mathbf F^{(o,f)}.
\end{equation}
Force balance on the swimmers gives
\begin{equation}
\mathbf F^{(o,s)}
+
\mathbf F^{(f,s)}
=
0.
\end{equation}
Since Newton's third law implies
$\mathbf F^{(s,f)}=-\mathbf F^{(f,s)}$, we find
\begin{equation}
\label{swimmer_force_transfer}
\mathbf F^{(s,f)}
=
\mathbf F^{(o,s)}.
\end{equation}
Combining Eqs.~\eqref{Ftot_fluid_decomposition},
\eqref{Fext_balance}, and \eqref{swimmer_force_transfer}, we obtain
\begin{equation}
\label{Ftot_equals_Fext}
\mathbf F^{(\mathrm{tot})}_{fl}
=
\mathbf F^{(\mathrm{ext})}.
\end{equation}
Thus the quenched, velocity-independent component of the external force
required to keep the obstacles fixed is equal to the monopolar force
density driving the fluid in the Brinkman equation.

In addition to this monopolar forcing, the fluid is driven by dipolar
contributions associated with the intrinsic propulsion of the force-free
swimmers or higher-order contributions from obstacles. The leading far-field flow generated by these is a stresslet \cite{Pedley_1992,Lauga_PRL_2016}. In a
long-wavelength expansion, such dipolar forcing contains an additional
spatial gradient relative to the monopolar forcing generated by the pinned
obstacles. It is therefore subleading for the large-scale correlations
considered here and will be neglected. In
Appendix~\ref{sec:force_time_scaling}, we further show that time-dependent
fluctuations about the stationary disorder-induced forcing are subdominant
at long times.

We consequently model the stationary coarse-grained force densities as
zero-mean, short-ranged, statistically isotropic quenched Gaussian random
fields:
\begin{eqnarray}
\overline{F_{\alpha}^{(o,s)}(\mathbf r)}
=
\overline{F_{\alpha}^{(o,f)}(\mathbf r)}
&=&
0,
\label{1_a}
\\
\overline{
F_{\alpha}^{(o,s)}(\mathbf r)
F_{\beta}^{(o,s)}(\mathbf r')
}
&=&
\chi_{s,o}^{2}
\delta_{\alpha\beta}
\delta(\mathbf r-\mathbf r'),
\label{2_a}
\\
\overline{
F_{\alpha}^{(o,f)}(\mathbf r)
F_{\beta}^{(o,f)}(\mathbf r')
}
&=&
\chi_{f,o}^{2}
\delta_{\alpha\beta}
\delta(\mathbf r-\mathbf r'),
\label{3_a}
\\
\overline{
F_{\alpha}^{(o,s)}(\mathbf r)
F_{\beta}^{(o,f)}(\mathbf r')
}
&=&
\chi_{s,o,f}
\delta_{\alpha\beta}
\delta(\mathbf r-\mathbf r').
\label{4_a}
\end{eqnarray}
Here the overline denotes an average over realizations of the quenched
disorder. The cross-covariance amplitude $\chi_{s,o,f}$ need not be positive
and is constrained by
\begin{equation}
|\chi_{s,o,f}|
\leq
\chi_{s,o}\chi_{f,o}.
\end{equation}
The dependence of these amplitudes on the mean swimmer density $\rho_0$,
the activity, and the microscopic properties of the obstacles is left
implicit.

Using Eq.~\eqref{Fext_balance}, the external force-density field obeys
\begin{eqnarray}
\overline{F_{\alpha}^{(\mathrm{ext})}(\mathbf r)}
&=&
0,
\label{corr_force_1}
\\
\overline{
F_{\alpha}^{(\mathrm{ext})}(\mathbf r)
F_{\beta}^{(\mathrm{ext})}(\mathbf r')
}
&=&
\chi^{2}
\delta_{\alpha\beta}
\delta(\mathbf r-\mathbf r'),
\label{corr_force_2}
\\
\chi^{2}
&=&
\chi_{s,o}^{2}
+
\chi_{f,o}^{2}
+
2\chi_{s,o,f}.
\label{corr_force_3}
\end{eqnarray}
The Gaussian assumption is made for calculational convenience, allowing
higher-order disorder averages to be reduced using Wick's theorem. At the
perturbative level considered below, the long-distance scaling of the
two-point correlations is controlled by the short-ranged and statistically
isotropic character of the disorder correlations, while the covariance
amplitudes determine nonuniversal prefactors.

In the following section, we determine the spatial correlations of the
fluid velocity field $\mathbf v(\mathbf r)$ generated by the quenched
external forcing $\mathbf F^{(\mathrm{ext})}(\mathbf r)$. We then examine
how this random flow modifies the steady-state swimmer-density correlations
in the presence of the direct quenched force density
$\mathbf F^{(o,s)}(\mathbf r)$.

\section{Fluid velocity-velocity correlations}
\label{sec:velocity_correlation}

We now determine the spatial correlations of the fluid velocity generated by
the quenched random force density introduced in the previous section. Starting
from Eqs.~\eqref{flow_eq_real_intro} and \eqref{incompressibility_intro}, the
Brinkman equation in Fourier space reads
\begin{align}
(\eta q^2+\gamma)\widetilde v_\beta(\mathbf q)
+i q_\beta \widetilde p(\mathbf q)
&=
\widetilde F_\beta^{(\mathrm{ext})}(\mathbf q),
\label{flow_eq_fourier}
\\
q_\alpha \widetilde v_\alpha(\mathbf q)
&=
0.
\label{incompressible_fourier}
\end{align}
The quenched external force density has zero mean and correlations
\begin{equation}
\overline{
\widetilde F_\alpha^{(\mathrm{ext})}(\mathbf q)
\widetilde F_\beta^{(\mathrm{ext})}(\mathbf q')
}
=
(2\pi)^d
\chi^2
\delta_{\alpha\beta}
\delta(\mathbf q+\mathbf q').
\label{force_correlation_fourier}
\end{equation}

Applying the transverse projector
$P_{\alpha\beta}(\mathbf q)
=\delta_{\alpha\beta}-q_\alpha q_\beta/q^2$
eliminates the pressure and gives
\begin{equation}
\widetilde v_\alpha(\mathbf q)
=
\frac{
P_{\alpha\beta}(\mathbf q)
\widetilde F_\beta^{(\mathrm{ext})}(\mathbf q)
}
{\eta q^2+\gamma}.
\label{velocity_force_1}
\end{equation}

Because the random forcing has zero mean and the fluid velocity
depends linearly on it, $\overline{\mathbf v}=0$. Thus, the connected
and ordinary velocity correlations coincide \footnote{i.e., $\overline{AB}_{c}
\equiv \overline{AB}$}. Using the disorder correlations above and the projector identity
$P_{\alpha\lambda}P_{\lambda\beta}=P_{\alpha\beta}$, we obtain
\begin{equation}
S_{\alpha\beta}^{(v)}(\mathbf q,\mathbf q')
\equiv
\overline{
\widetilde v_\alpha(\mathbf q)
\widetilde v_\beta(\mathbf q')
}
=
(2\pi)^d
\frac{\chi^2}{\gamma^2}
\frac{
P_{\alpha\beta}(\mathbf q)
}{
(1+\nu^2q^2)^2
}
\delta(\mathbf q+\mathbf q')\;.
\label{structure_factor_0}
\end{equation} 

Equation~\eqref{structure_factor_0} contains two qualitatively distinct
structures. The scalar factor $1/(1+\nu^2q^2)^2$ describes the crossover
produced by Brinkman friction, whereas the transverse projector
$P_{\alpha\beta}(\mathbf q)
=\delta_{\alpha\beta}-q_\alpha q_\beta/q^2$
is nonanalytic at $\mathbf q=0$. The Brinkman denominator controls the
crossover at $r\sim\nu$, while the nonanalytic transverse projector survives
in the friction-dominated regime and is responsible for algebraic
velocity correlations at $r\gg\nu$.

The crossover length separates two regimes. At separations $r\ll\nu$,
the short-distance behavior is controlled by the large-wavevector,
Stokes-dominated part of the Brinkman response. We refer to this as the
``wet'' regime. At separations $r\gg\nu$, the long-distance behavior is
controlled by the small-wavevector regime, in which friction dominates
over viscous stresses. We refer to this as the ``dry'' regime. These labels characterize the hydrodynamic
response of the fluid and should not be interpreted as implying that fluid
advection necessarily dominates the swimmer dynamics in the corresponding
regime.

\subsection{Wet regime: $r\ll\nu$}

To determine the velocity correlations in the wet regime, it is important
to Fourier transform the full structure factor in
Eq.~\eqref{structure_factor_0} before expanding in $r/\nu$. Simply replacing
the Brinkman denominator by its large-$q$ asymptotic form would introduce an
artificial infrared divergence. The full Fourier transform is derived in
Appendix~\ref{app:velocity_correlation}.

We define the real-space velocity correlation function as
\begin{equation}
C_{\alpha\beta}^{(v)}(\mathbf r)
\equiv
\overline{
v_\alpha(\mathbf r)
v_\beta(\mathbf 0)
}.
\label{velocity_correlation_definition}
\end{equation}
For $d=2$, expansion of the exact Fourier transform for $r/\nu\ll1$ gives
\begin{align}
C_{\alpha\beta}^{(v)}(\mathbf r)
\Big|_{d=2}
&=
\frac{\chi^2\nu^2}{4\pi\eta^2}
\Bigg[
\delta_{\alpha\beta}
\left(
\frac{1}{2}
+
\frac{3}{8}
\frac{r^2}{\nu^2}
\ln\frac{r}{\nu}
\right)
\nonumber\\
&\hspace{2.0cm}
-
\frac{1}{4}
\frac{r_\alpha r_\beta}{r^2}
\frac{r^2}{\nu^2}
\ln\frac{r}{\nu}
+
\mathcal O\left(\frac{r^2}{\nu^2}\right)
\Bigg].
\label{vel_correlation_wet_2d}
\end{align}
The omitted terms of order $r^2/\nu^2$ are analytic quadratic
contributions. The leading nonanalytic separation-dependent correction is
therefore proportional to $r^2\ln(r/\nu)$.

In three dimensions we similarly obtain
\begin{align}
C_{\alpha\beta}^{(v)}(\mathbf r)
\Big|_{d=3}
&=
\frac{\chi^2\nu}{4\pi\eta^2}
\Bigg[
\delta_{\alpha\beta}
\left(
\frac{1}{3}
-
\frac{3r}{8\nu}
\right)
+
\frac{r_\alpha r_\beta}{r^2}
\frac{r}{8\nu}
+
\mathcal O\left(\frac{r^2}{\nu^2}\right)
\Bigg].
\label{vel_correlation_wet_3d}
\end{align}
Thus, the leading separation-dependent correction is linear in $r$ in
three dimensions.

These results exhibit the tensorial structure imposed by incompressibility.
For diagonal components, the correlation contains a finite value at
$r=0$ together with a distance-dependent correction. Off-diagonal
components arise entirely from the anisotropic term proportional to
$r_\alpha r_\beta$ and therefore depend on both the magnitude and direction
of the separation vector. The leading separation-dependent corrections are
$r^2\ln(r/\nu)$ in two dimensions and $r$ in three dimensions.

\subsection{Dry regime: $r\gg\nu$}

At distances much larger than the crossover length, the relevant
wavevectors satisfy $q\nu\ll1$. The scalar part of
Eq.~\eqref{structure_factor_0} can therefore be expanded as
$(1+\nu^2q^2)^{-2}=1+\mathcal O(q^2\nu^2)$, giving
\begin{equation}
S_{\alpha\beta}^{(v)}(\mathbf q,\mathbf q')
\simeq
(2\pi)^d
\frac{\chi^2}{\gamma^2}
P_{\alpha\beta}(\mathbf q)
\delta(\mathbf q+\mathbf q').
\label{structure_factor_vel_dry}
\end{equation}

The analytic part proportional to $\delta_{\alpha\beta}$ contributes only
a local contact term in real space and therefore does not determine the
correlations at nonzero separation. The long-distance behavior instead
comes from the nonanalytic term $-q_\alpha q_\beta/q^2$ in the transverse
projector.

For $r>0$, the inverse Fourier transform can be written as
\begin{equation}
C_{\alpha\beta}^{(v)}(\mathbf r)
=
\frac{\chi^2}{\gamma^2}
\partial_\alpha\partial_\beta G_d(\mathbf r),
\label{dry_corr_green}
\end{equation}
where $G_d$ is the Green function of $-\nabla^2$. In three dimensions,
$G_3(\mathbf r)=1/(4\pi r)$, which gives
\begin{equation}
C_{\alpha\beta}^{(v)}(\mathbf r)
\Big|_{d=3}
=
\frac{1}{4\pi}
\left(\frac{\chi}{\gamma}\right)^2
\left[
-\frac{\delta_{\alpha\beta}}{r^3}
+
\frac{3r_\alpha r_\beta}{r^5}
\right],
\qquad
r\gg\nu.
\label{3d_v_corr}
\end{equation}
In two dimensions,
$G_2(\mathbf r)=-(1/2\pi)\ln r$ up to an additive constant, yielding
\begin{equation}
C_{\alpha\beta}^{(v)}(\mathbf r)
\Big|_{d=2}
=
\frac{1}{2\pi}
\left(\frac{\chi}{\gamma}\right)^2
\left[
-\frac{\delta_{\alpha\beta}}{r^2}
+
\frac{2r_\alpha r_\beta}{r^4}
\right],
\qquad
r\gg\nu.
\label{2d_v_corr}
\end{equation}

Thus, at distances much larger than the crossover length,
\begin{equation}
C_{\alpha\beta}^{(v)}(\mathbf r)\sim r^{-d}.
\end{equation}
We stress again that the algebraic tail is a direct consequence of the nonanalytic transverse
projection imposed by incompressibility.

Equations~\eqref{vel_correlation_wet_2d},
\eqref{vel_correlation_wet_3d}, \eqref{3d_v_corr}, and
\eqref{2d_v_corr} constitute our first main result. Quenched bulk forcing
produces velocity correlations with qualitatively different forms on the
two sides of the hydrodynamic crossover length. For $r\ll\nu$, their leading separation-dependent corrections are
proportional to $r^2\ln(r/\nu)$ in two dimensions and to $r$ in three
dimensions. For $r\gg\nu$, the correlations decay as
$r^{-d}$ because of the incompressibility constraint.

\begin{figure*}
    \centering
    \includegraphics[width=0.24\linewidth]{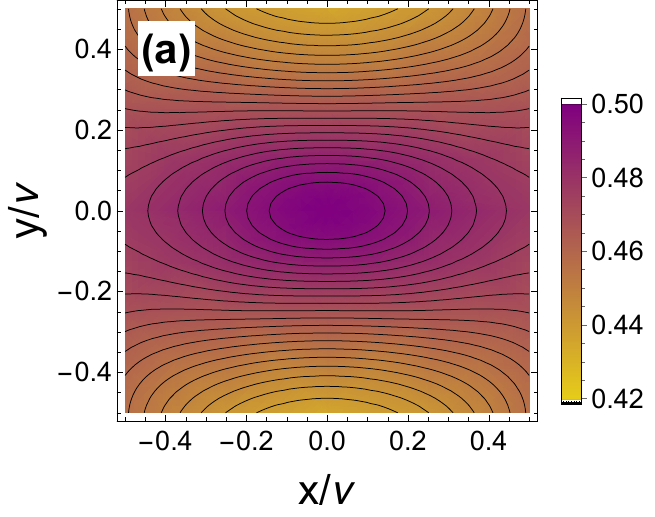}\hfill
    \includegraphics[width=0.25\linewidth]{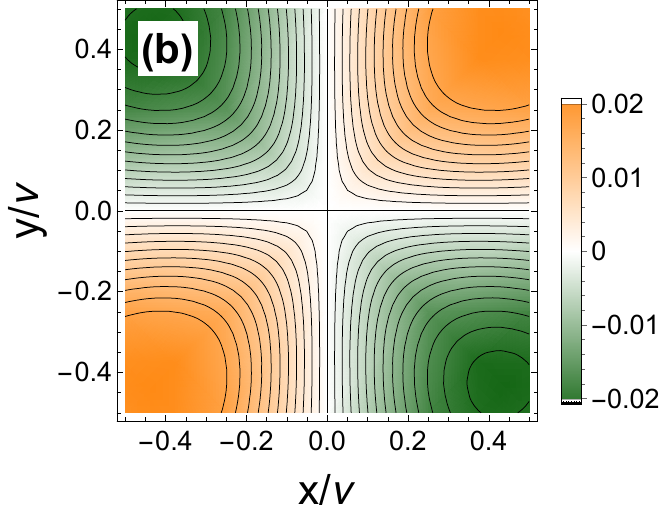}\hfill
    \includegraphics[width=0.24\linewidth]{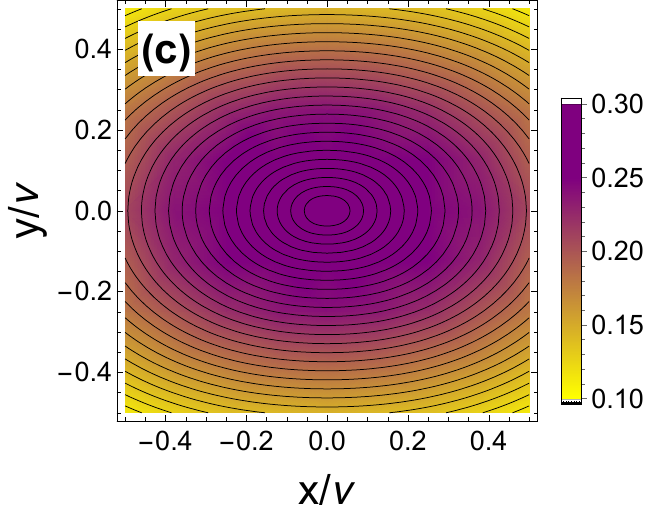}\hfill
    \includegraphics[width=0.25\linewidth]{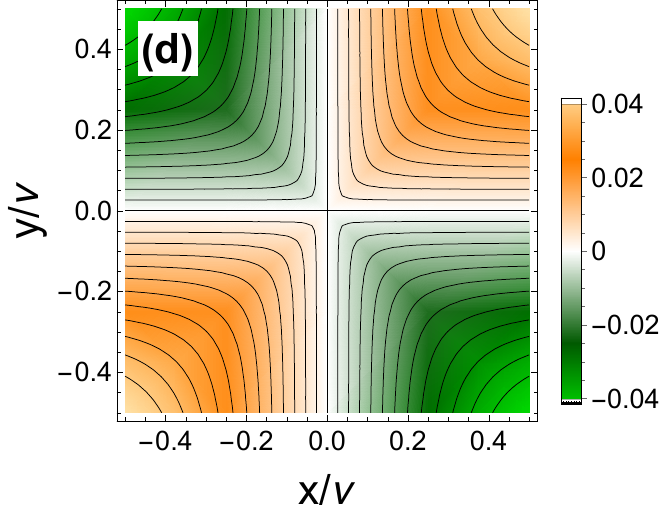}

    \vspace{0.3cm}

    \includegraphics[width=0.24\linewidth]{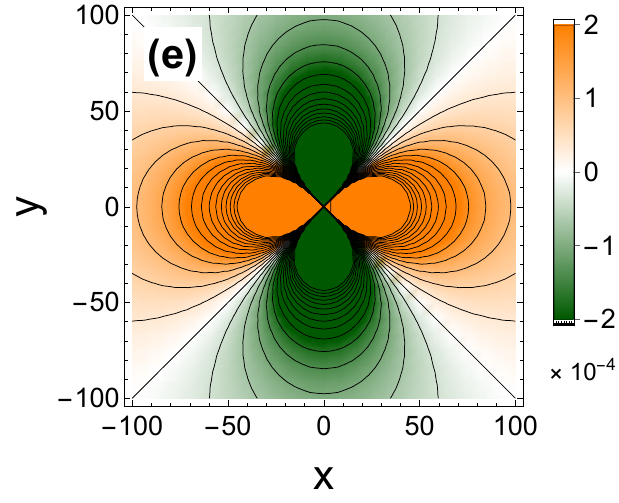}\hfill
    \includegraphics[width=0.24\linewidth]{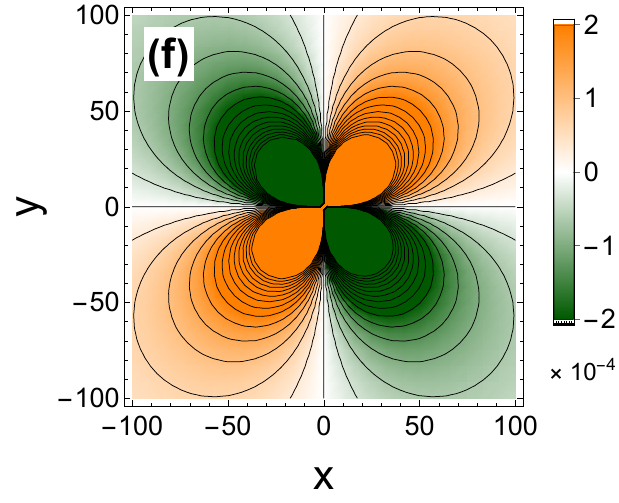}\hfill
    \includegraphics[width=0.24\linewidth]{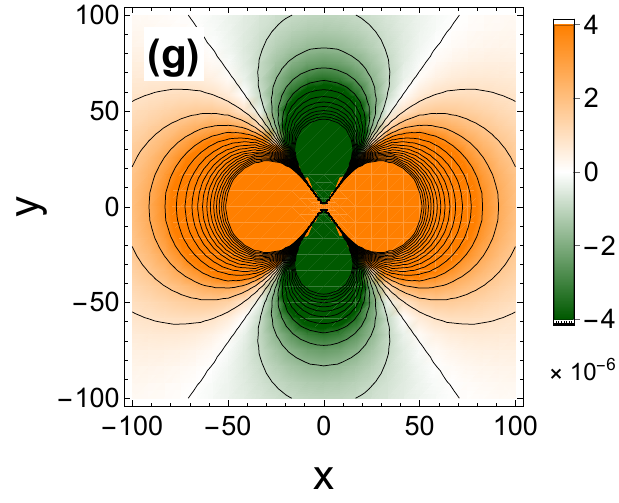}\hfill
    \includegraphics[width=0.24\linewidth]{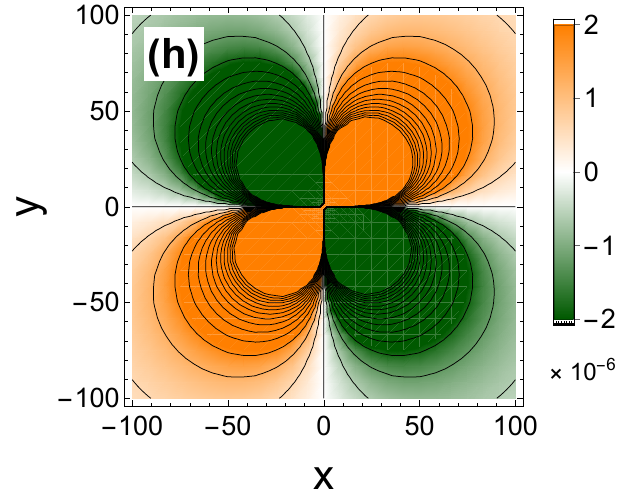}

    \caption{Velocity correlations generated by quenched bulk forcing. Top row: \(C_{xx}^{(v)}\) and \(C_{xy}^{(v)}\) in the \((x/\nu,y/\nu)\) plane in the wet regime. Bottom row: the corresponding correlations in the dry regime, shown in the \((x,y)\) plane. The first two columns present the two-dimensional results, with \(C_{xx}^{(v)}\) on the left and \(C_{xy}^{(v)}\) on the right. The last two columns present the corresponding three-dimensional correlations in the \(z=0\) plane.}
    \label{fig:vel_corr}
\end{figure*}

The tensorial structure of these correlations is illustrated in
Fig.~\ref{fig:vel_corr}.

\section{Density correlations of active swimmers}\label{sec:density_correlation}

We now calculate the steady-state density profile $\rho(\mathbf r)$ by
solving the time-independent form of
Eq.~\eqref{drift-diffusion_equation_intro} perturbatively in the
strength of the quenched disorder. To organize the
expansion, we introduce a bookkeeping parameter $\epsilon$ multiplying
the random force fields. Since the Brinkman equation is linear in the
forcing, the induced fluid velocity is of the same order in $\epsilon$.
We therefore make the replacements
\begin{align}\label{v_replace}
\mathbf v(\mathbf r)
&\rightarrow
\epsilon\mathbf v(\mathbf r), \\
\mathbf F^{(o,s)}(\mathbf r)
&\rightarrow
\epsilon\mathbf F^{(o,s)}(\mathbf r),
\label{F_replace}
\end{align}
and expand the steady-state density as
\begin{align}
\rho(\mathbf r)
=
\rho^{(0)}(\mathbf r)
+\epsilon\rho^{(1)}(\mathbf r)
+\epsilon^2\rho^{(2)}(\mathbf r)
+\epsilon^3\rho^{(3)}(\mathbf r)
+O(\epsilon^4).
\label{density_perturbation_expansion}
\end{align}

Substituting Eqs.~\eqref{v_replace}, \eqref{F_replace}, and
\eqref{density_perturbation_expansion} into
Eq.~\eqref{drift-diffusion_equation_intro} and collecting equal powers of
$\epsilon$, we obtain a hierarchy of equations for the steady-state density
corrections. At zeroth order, the solution is homogeneous,
$\rho^{(0)}(\mathbf r)=\rho_0$. At first order, the advective contribution
from the homogeneous density vanishes because
$\nabla\cdot\mathbf v=0$, and therefore
\begin{align}
D\nabla^2\rho^{(1)}(\mathbf r)
&=
\mu\nabla\cdot\mathbf F^{(o,s)}(\mathbf r).
\label{density_first_order}
\end{align}
At all higher orders,
\begin{align}
D\nabla^2\rho^{(n)}(\mathbf r)
=
\nabla\cdot\left[
\mathbf v(\mathbf r)\rho^{(n-1)}(\mathbf r)
\right],
\qquad n\geq2.
\label{density_higher_orders}
\end{align}
Thus, the first-order density inhomogeneity is generated directly by the
quenched obstacle-swimmer force, while the incompressible flow acts only on
density inhomogeneities generated at lower orders.

We now consider the connected density correlation function
\begin{equation}
C^{(\rho)}(\mathbf r,\mathbf r')
\equiv
\overline{\rho(\mathbf r)\rho(\mathbf r')}_c.
\end{equation}
Using the expansion in Eq.~\eqref{density_perturbation_expansion}, we obtain,
up to order $\epsilon^4$,
\begin{align}
C^{(\rho)}(\mathbf r,\mathbf r')
&=
\epsilon^2 C_1^{(\rho)}(\mathbf r,\mathbf r')
+
\epsilon^4 C_2^{(\rho)}(\mathbf r,\mathbf r')
+
\mathcal O(\epsilon^6),
\label{correlation_decompose_general}
\end{align}
with
\begin{align}
C_1^{(\rho)}(\mathbf r,\mathbf r')
&=
\overline{
\rho^{(1)}(\mathbf r)
\rho^{(1)}(\mathbf r')
}_c,
\label{C_1}
\\
C_2^{(\rho)}(\mathbf r,\mathbf r')
&=
\overline{
\rho^{(2)}(\mathbf r)
\rho^{(2)}(\mathbf r')
}_c
+
\overline{
\rho^{(3)}(\mathbf r)
\rho^{(1)}(\mathbf r')
}_c \nonumber \\
& \hspace{0.5 cm} +
\overline{
\rho^{(1)}(\mathbf r)
\rho^{(3)}(\mathbf r')
}_c.
\label{C_2}
\end{align}
Odd powers of $\epsilon$ vanish after disorder averaging because the density
corrections are polynomials in the zero-mean Gaussian disorder fields. In
particular, the terms of order $\epsilon^3$ contain odd moments of the
disorder and therefore vanish.

\subsection{$\epsilon^2$ order density correlation}
At order $\epsilon^2$, the density correlation is determined entirely by
the first-order density field $\rho^{(1)}$. Fourier transforming
Eq.~\eqref{density_first_order} gives
\begin{equation}
\widetilde{\rho}^{(1)}(\mathbf q)
=
-\frac{i\mu}{Dq^2}
q_\alpha
\widetilde F_\alpha^{(o,s)}(\mathbf q).
\label{density_1st_order}
\end{equation}
We define the first-order density structure factor as
\begin{equation}
S^{(\rho)}_1(\mathbf q,\mathbf q')
\equiv
\overline{
\widetilde\rho^{(1)}(\mathbf q)
\widetilde\rho^{(1)}(\mathbf q')
}_c.
\end{equation}
Since the disorder has zero mean, $\overline{\widetilde\rho^{(1)}(\mathbf q)}=0$, the connected and
ordinary two-point functions coincide at this order. Using
Eq.~\eqref{density_1st_order} together with the force covariance in
Eq.~\eqref{2_a}, we obtain
\begin{equation}
S^{(\rho)}_1(\mathbf q,\mathbf q')=
(2\pi)^d
\frac{\mu^2\chi_{s,o}^2}{D^2}
\frac{\delta(\mathbf q+\mathbf q')}{q^2}.
\label{correlation_1_general}
\end{equation}
Hence, the first-order structure factor exhibits a $1/q^2$ scaling identical to that found in the dry case \cite{Ro_PRL_2021}. The factor
$\delta(\mathbf q+\mathbf q')$ in Eq.~\eqref{correlation_1_general} reflects the statistical translational invariance of the disorder ensemble. Henceforth, we use $\mathbf r$ to denote this separation vector and $r=|\mathbf r|$ its magnitude. The inverse Fourier transform then yields
\begin{align}\label{3d_rho_c1}
    C^{(\rho)}_{1}(\mathbf{r})\Big|_{d=3} &=  \frac{\mu^2 \chi^{2}_{s,o} }{4 \pi D^2} \frac{1}{r}, \\ 
    C^{(\rho)}_{1}(\mathbf{r})\Big|_{d=2} &\simeq  \frac{\mu^2 \chi^{2}_{s,o} }{2 \pi D^2} \ln{\left( \frac{L}{r}\right)}.
     \label{2d_rho_c1}
\end{align}
Here, $L$ is the linear system size and serves as an infrared (IR) cutoff. 
\subsection{$\epsilon^4$ order density correlation}
At order $\epsilon^4$, the density correlation function
$C^{(\rho)}_2$, defined in Eq.~\eqref{C_2}, contains the correlation
of the second-order density correction with itself and the two
cross-correlations between the first- and third-order density
corrections. Fourier transforming Eq.~\eqref{density_higher_orders} gives
\begin{align}
\widetilde{\rho}^{(2)}(\mathbf q)
=
-\frac{i q_\alpha}{Dq^2}
\int\frac{d\mathbf k}{(2\pi)^d}
\widetilde v_\alpha(\mathbf k)
\widetilde\rho^{(1)}(\mathbf q-\mathbf k).
\label{density_2nd_order_wet}
\end{align}
Applying the same recursion once more, we obtain
\begin{align}
\widetilde{\rho}^{(3)}(\mathbf q)
&=
-\frac{q_\alpha}{D^2q^2}
\int\frac{d\mathbf k}{(2\pi)^d}
\int\frac{d\mathbf k'}{(2\pi)^d}
\frac{q_\beta-k_\beta}{|\mathbf q-\mathbf k|^2}
\widetilde v_\alpha(\mathbf k) \nonumber \\
& \hspace{2 cm}
\widetilde v_\beta(\mathbf k')
\widetilde\rho^{(1)}(\mathbf q-\mathbf k-\mathbf k').
\label{density_3rd_order_wet}
\end{align}

Unlike the first-order density correction, the higher-order corrections
depend explicitly on the random fluid velocity. Their behavior therefore
reflects the hydrodynamic crossover at the length scale $\nu$. We define
the order-$\epsilon^4$ density structure factor, corresponding to
$C_2^{(\rho)}$, by
\begin{align}
S^{(\rho)}_2(\mathbf q,\mathbf q')
={}&
\overline{
\widetilde{\rho}^{(2)}(\mathbf q)
\widetilde{\rho}^{(2)}(\mathbf q')
}_c
+
\overline{
\widetilde{\rho}^{(3)}(\mathbf q)
\widetilde{\rho}^{(1)}(\mathbf q')
}_c
\nonumber\\
&+
\overline{
\widetilde{\rho}^{(1)}(\mathbf q)
\widetilde{\rho}^{(3)}(\mathbf q')
}_c.
\label{S2_q_defn}
\end{align}
The first two contributions to Eq.~\eqref{S2_q_defn} are
\begin{widetext}
\begin{align}
\overline{\widetilde\rho^{(2)}(\mathbf q)\widetilde\rho^{(2)}(\mathbf q')}_c
&=
-\frac{q_\alpha q'_\beta}{D^2q^2q'^2}
\int\frac{d\mathbf k}{(2\pi)^d}
\int\frac{d\mathbf k'}{(2\pi)^d}
\overline{\left[\widetilde v_\alpha(\mathbf k)\widetilde\rho^{(1)}(\mathbf q-\mathbf k)\right]
\left[\widetilde v_\beta(\mathbf k')\widetilde\rho^{(1)}(\mathbf q'-\mathbf k')\right]}_c,
\label{sq_density_wet_formula_1}
\\
\overline{\widetilde\rho^{(3)}(\mathbf q)\widetilde\rho^{(1)}(\mathbf q')}_c
&=
-\frac{q_\alpha}{D^2q^2}
\int\frac{d\mathbf k}{(2\pi)^d}
\int\frac{d\mathbf k'}{(2\pi)^d}
\frac{q_\beta-k_\beta}{|\mathbf q-\mathbf k|^2}
\overline{\widetilde v_\alpha(\mathbf k)\widetilde v_\beta(\mathbf k')
\widetilde\rho^{(1)}(\mathbf q-\mathbf k-\mathbf k')
\widetilde\rho^{(1)}(\mathbf q')}_c.
\label{sq_density_wet_formula_2}
\end{align}
\end{widetext}
Since $\widetilde{\mathbf v}$ and $\widetilde\rho^{(1)}$ are
linear in Gaussian random force fields, the four-point correlations
can be evaluated using Wick's theorem. The cross-correlation
between these two fields vanishes. Indeed, using
Eqs.~\eqref{velocity_force_1} and \eqref{density_1st_order},
together with the disorder correlations in Sec.~\ref{model_section}, we find
\begin{equation}
\overline{
\widetilde v_\alpha(\mathbf q)
\widetilde\rho^{(1)}(\mathbf q')
}
\propto
P_{\alpha\beta}(\mathbf q)q_\beta
\delta(\mathbf q+\mathbf q')
=0.
\end{equation}
This follows from the transverse nature of the incompressible
velocity field, whereas the first-order density response
depends on the longitudinal component of the random forcing.
Consequently, only contractions between two velocity fields
and between two first-order density fields contribute.
The four-point correlations then factorize as
\begin{widetext}
\begin{align}
\overline{[\widetilde{v}_{\alpha}(\mathbf{k}) \widetilde{\rho}^{(1)}(\mathbf{q} - \mathbf{k})][\widetilde{v}_{\alpha_{1}}(\mathbf{k'})  \widetilde{\rho}^{(1)}(\mathbf{q}\,' - \mathbf{k'})]}_{c} &= S^{(v)}_{\alpha,\alpha_{1}}(\mathbf{k},\mathbf{k}') S^{(\rho)}_{1}(\mathbf{q}-\mathbf{k},\mathbf{q}'-\mathbf{k}'), \\
\overline{[\widetilde{v}_{\alpha}(\mathbf{k}) \widetilde{v}_{\alpha_{1}}(\mathbf{k'})\widetilde{\rho}^{(1)}(\mathbf{q} - \mathbf{k} -\mathbf{k}\,')]  \widetilde{\rho}^{(1)}(\mathbf{q}\,')}_{c} &= S^{(v)}_{\alpha,\alpha_{1}}(\mathbf{k},\mathbf{k}') S^{(\rho)}_{1}(\mathbf{q}-\mathbf{k} - \mathbf{k}',\mathbf{q}').
\end{align}
\end{widetext}
Substituting the velocity and first-order density structure factors from
Eqs.~\eqref{structure_factor_0} and \eqref{correlation_1_general}
into Eqs.~\eqref{sq_density_wet_formula_1} and
\eqref{sq_density_wet_formula_2}, we obtain
\begin{align}
\overline{
\widetilde{\rho}^{(2)}(\mathbf q)
\widetilde{\rho}^{(2)}(\mathbf q')
}_c
&=
-\overline{
\widetilde{\rho}^{(3)}(\mathbf q)
\widetilde{\rho}^{(1)}(\mathbf q')
}_c
\nonumber\\
&=
\mathcal{A}
\frac{\delta(\mathbf q+\mathbf q')}{q^2}
\int d \mathbf{k}\,
\frac{\sin^2\theta}
{(1+\nu^2k^2)^2|\mathbf q-\mathbf k|^2},
\label{sq_density_wet_formula_1_2}
\end{align}
where $\theta$ is the angle between $\mathbf q$ and $\mathbf k$. The prefactor $\mathcal{A}$ is defined as 
\begin{align}
    \mathcal{A}=\frac{\mu^2\chi^2\chi_{s,o}^2}{\gamma^2D^4}.
\end{align}
Equations~\eqref{sq_density_wet_formula_1_2} and
\eqref{S2_q_defn} show that the first two contributions to
$S_2^{(\rho)}$ cancel exactly. The remaining contribution is
$\overline{\widetilde\rho^{(1)}(\mathbf q)
\widetilde\rho^{(3)}(\mathbf q')}_c$.
By symmetry under the interchange of $\mathbf q$ and
$\mathbf q'$, and using translational invariance, we obtain
\begin{align}
S_2^{(\rho)}(\mathbf q,\mathbf q')
=
-\mathcal{A}
\frac{\delta(\mathbf q+\mathbf q')}{q^2}
\int d \mathbf{k}\,
\frac{\sin^2\theta}
{(1+\nu^2k^2)^2|\mathbf q-\mathbf k|^2}.
\label{sq_density_wet}
\end{align}
Performing the angular integration in Eq.~\eqref{sq_density_wet},
using spherical coordinates in three dimensions and polar coordinates
in two dimensions, we obtain
\begin{equation}
S^{(\rho)}_{2}(\mathbf q,\mathbf q')
=
-\mathcal{A}
\frac{\delta(\mathbf q+\mathbf q')}{q^2}
\int_0^\infty dk\,
\frac{k^{d-3}}{(1+\nu^2k^2)^2}
\phi_d\left(\frac{k}{q}\right),
\label{correlation_2_general_app3}
\end{equation}
where the dimension-dependent functions $\phi_d(z)$ are given by
\begin{equation}
\phi_d(z)=
\begin{cases}
(1+z^2)-\dfrac{(1-z^2)^2}{2z}
\ln\left(\dfrac{1+z}{|1-z|}\right), & d=3,\\[8pt]
z^2\Theta(1-z)+\Theta(z-1), & d=2.
\end{cases}
\label{phi_d_z}
\end{equation}

Equation~\eqref{correlation_2_general_app3} is valid for arbitrary
$q\nu$. To determine its asymptotic behavior, we separate the
momentum integral into two regions, $k<1/\nu$ and $k>1/\nu$,
corresponding to friction-dominated and viscous-dominated fluid
modes, respectively. Approximating
$(1+\nu^2k^2)^{-2}$ by $1$ in the first region and by
$(\nu k)^{-4}$ in the second, we obtain
\begin{align}
S^{(\rho)}_2(\mathbf q,\mathbf q')
&\simeq
-\pi \mathcal{A}
\frac{\delta(\mathbf q+\mathbf q')}{q^2}
\Bigg[
\int_0^{1/\nu} dk\,k^{d-3}\phi_d\left(\frac{k}{q}\right) \nonumber \\
&
+
\frac{1}{\nu^4}
\int_{1/\nu}^{\infty} dk\,k^{d-7}
\phi_d\left(\frac{k}{q}\right)
\Bigg].
\label{correlation_2_general_app3_new}
\end{align}
This approximation captures the leading wavevector dependence
in the wet ($q\nu\gg1$) and dry ($q\nu\ll1$) regimes,
although the numerical value of the prefactor depends on the treatment
of the crossover region $k\sim1/\nu$.

\subsubsection{Wet regime, $q\nu \gg 1$}
We now evaluate Eq.~\eqref{correlation_2_general_app3_new} in the
wet regime, $q\nu\gg1$. In both two and three dimensions, the
low- and high-momentum sectors contribute at the same leading
order, yielding $S_2^{(\rho)}\sim q^{-4}$. Using the
momentum-splitting approximation introduced above, we obtain
\begin{align}
\left.
\lim_{q\nu\gg1}S^{(\rho)}_{2}(\mathbf q,\mathbf q')
\right|_{\substack{d=3}}
&\simeq
-\frac{\mu^2\chi^2\chi_{s,o}^2}{\eta^2D^4}
\frac{\delta(\mathbf q+\mathbf q')}{q^4}
\left(\frac{32\pi\nu}{9}\right),
\label{wet_sq2_3d}\\
\left.
\lim_{q\nu\gg1}S^{(\rho)}_{2}(\mathbf q,\mathbf q')
\right|_{\substack{d=2}}
&\simeq
-\frac{\mu^2\chi^2\chi_{s,o}^2}{\eta^2D^4}
\frac{\delta(\mathbf q+\mathbf q')}{q^4}
\left(\pi\nu^2\right).
\label{wet_sq2_2d}
\end{align}
The detailed calculation is given in
Appendix~\ref{sec:app_density_correlation_wet}.
Unlike the leading-order contribution,
$S_1^{(\rho)}\sim q^{-2}$, the hydrodynamic correction
scales as $S_2^{(\rho)}\sim q^{-4}$ in both dimensions.
Thus, fluid advection produces a stronger wavevector
dependence of the density correlations in the wet regime.

We now take the inverse Fourier transform of the structure factors
$S_2^{(\rho)}(\mathbf q,\mathbf q')$ to obtain the density
correlations in real space. Since the wet-regime expressions
apply for $q\nu\gg1$, we introduce a lower wavevector cutoff
$q_{\mathrm{min}}=1/\nu$. In the limit $r\ll\nu$, we obtain
\begin{align}
C_2^{(\rho)}(\mathbf r)\Big|_{d=3}
&\simeq
-\frac{\mu^2\chi^2\chi_{s,o}^2}{\eta^2D^4}
\frac{2\nu^2}{9\pi^4}
\left(1-\frac{\pi r}{4\nu}\right),
\label{wet_cr2_3d}\\
C_2^{(\rho)}(\mathbf r)\Big|_{d=2}
&\simeq
-\frac{\mu^2\chi^2\chi_{s,o}^2}{\eta^2D^4}
\frac{\nu^4}{16 \pi^2}
\left[
1+\frac{r^2}{2\nu^2}
\ln\left(\frac{r}{2\nu}\right)
\right].
\label{wet_cr2_2d}
\end{align}
The numerical coefficients depend on the cutoff prescription
and on the momentum-splitting approximation used to obtain
the structure factors. Nevertheless, the signs, leading
spatial dependence, and dimensional dependence of the
prefactors are correctly captured. 

The leading separation-dependent contributions to
$C_2^{(\rho)}(r)$ therefore scale as $r$ in three
dimensions and as $r^2\ln(r/\nu)$ in two dimensions.
An important feature of the result is that the
hydrodynamic correction to the density structure
factor is negative, in contrast to the positive
leading-order contribution generated directly by
the quenched obstacle-swimmer force
[see Eqs.~\eqref{3d_rho_c1} and \eqref{2d_rho_c1}].
This can be understood physically from the effect
of incompressible advection on the density field.
Since the flow cannot generate density inhomogeneities
from a homogeneous state, its leading effect is to
redistribute the density fluctuations produced by
the quenched forcing. The resulting spatial mixing
tends to suppress these fluctuations, consistent
with the negative correction obtained perturbatively.

\subsubsection{Dry regime, $q\nu \ll 1$}
We now consider the dry regime, $q\nu\ll1$, using the
momentum-splitting approximation introduced above.
In three dimensions, both the low- and high-momentum
sectors contribute to the leading $q^{-2}$ behavior
of the density structure factor. In two dimensions,
the high-momentum sector also gives a $q^{-2}$
contribution, whereas the low-momentum sector
produces an additional logarithmic factor,
$\ln(1/q\nu)$, which dominates as $q\nu\to0$.
We find
\begin{align}
S_2^{(\rho)}(\mathbf q,\mathbf q')\Big|_{d=3}
&\simeq
-\frac{32\pi}{9\nu}
\frac{\mu^2\chi^2\chi_{s,o}^2}{\gamma^2D^4}
\frac{\delta(\mathbf q+\mathbf q')}{q^2},
\label{3d_density_structure_factor_dry}\\
S_2^{(\rho)}(\mathbf q,\mathbf q')\Big|_{d=2}
&\simeq
\pi\frac{\mu^2\chi^2\chi_{s,o}^2}{\gamma^2D^4}
\frac{\ln(q\nu)}{q^2}
\delta(\mathbf q+\mathbf q').
\label{2d_density_structure_factor_dry}
\end{align}
The detailed derivation is given in
Appendix~\ref{sec:app_density_correlation_wet}.
In three dimensions, the hydrodynamic correction has the same
$q^{-2}$ dependence as the leading-order density structure
factor, although its amplitude is negative. In two dimensions,
the correction is also negative, since $\ln(q\nu)<0$.
The additional logarithmic dependence can be understood from
a simple scaling argument. At large distances, the velocity
correlations decay as $C^{(v)}(r)\sim r^{-2}$
[see Eq.~\eqref{2d_v_corr}], implying that the typical
coarse-grained velocity fluctuation on scale $r$ behaves as
$v(r)\sim r^{-1}$. Consequently, the advective term
$\mathbf v\cdot\nabla\rho$ scales as $r^{-2}\rho$, which is the same as the diffusive term $D\nabla^2\rho$.
Hydrodynamic advection is therefore marginal in two
dimensions, consistent with the logarithmic correction
to the density structure factor in Eq.~\eqref{2d_density_structure_factor_dry}.

To obtain the real-space density correlations in the dry regime,
we inverse Fourier transform the structure factors in
Eqs.~\eqref{3d_density_structure_factor_dry} and
\eqref{2d_density_structure_factor_dry}.
Since these expressions apply for $q\nu\ll1$, we introduce
an upper wavevector cutoff $q_{\mathrm{max}}=1/\nu$.
In two dimensions, the Fourier integral is also infrared
divergent, requiring a lower cutoff $q_{\mathrm{min}}\sim1/L$,
where $L$ is the system size. For $\nu\ll r\ll L$,
we obtain
\begin{align}
C_2^{(\rho)}(\mathbf r)\Big|_{d=3}
&\simeq
-\frac{1}{9\pi^3\nu}
\frac{\mu^2\chi^2\chi_{s,o}^2}{\gamma^2D^4}
\frac{1}{r},
\label{3d_rho_c2_dry}\\
C_2^{(\rho)}(\mathbf r)\Big|_{d=2}
&\simeq
-\frac{1}{16\pi^2}
\frac{\mu^2\chi^2\chi_{s,o}^2}{\gamma^2D^4}
\ln\left(\frac{L}{r}\right)
\ln\left(\frac{Lr}{\nu^2}\right).
\label{2d_rho_c2_dry}
\end{align}
As in the wet regime, the numerical prefactors depend on
the momentum-splitting approximation and the cutoff
prescription. The signs, leading spatial dependence,
and dimensional dependence of the prefactors are,
however, correctly captured.

The hydrodynamic correction to the density correlations is
negative in both dimensions, as in the wet regime. In three
dimensions, it decays as $1/r$, with the same spatial dependence
as the leading $\mathcal{O}(\epsilon^2)$ contribution
[Eq.~\eqref{3d_rho_c1}]. Thus, hydrodynamic advection modifies
the amplitude of the density correlations without changing
their large-distance scaling. In two dimensions, the situation
is qualitatively different. The $\mathcal{O}(\epsilon^4)$
correction contains an additional logarithmic factor relative
to the leading $\ln(L/r)$ dependence
[Eq.~\eqref{2d_rho_c1}]. This reflects the marginality of hydrodynamic advection in two dimensions.
Comparing Eqs.~\eqref{correlation_1_general}
and~\eqref{2d_density_structure_factor_dry}, the ratio of the two structure factors is
\begin{equation}
\frac{S^{(\rho)}_{2}}{S^{(\rho)}_{1}}
=-\frac{\chi^{2}}{4\pi\gamma^{2}D^{2}}\ln\left(\frac{1}{q\nu}\right),
\label{ratio_2d}
\end{equation}
which grows logarithmically with scale. The consequences for the large-scale
behavior are examined in Sec.~\ref{sec:RG}.

\section{Self-consistency of the perturbative expansion and renormalization group approach}\label{sec:RG}
The perturbative results of Sec.~\ref{sec:density_correlation} can fail at large scales in two distinct ways: the density variations can become comparable to the mean density, and the advective correction can become comparable to the leading term. We examine the two in turn, beginning with the density variations. We consider the variance of density differences between points separated by $l=|{\bf l}|$, defined as $\overline{\delta\rho^{2}(l)} \equiv \overline{[\rho(\mathbf{r}+\mathbf{l}) - \rho(\mathbf{r})]^2}$. This relates directly to the real-space connected correlation function $C^{(\rho)}(r)$ through
\begin{eqnarray}\label{density_fluctuation_l}
\overline{\delta\rho^2(l)}
\simeq
2\left[C^{(\rho)}(a)-C^{(\rho)}(l)\right],
\end{eqnarray}
where $a \sim \mathcal{O}(l_p)$, or the microscopic length scale over which the quenched potential varies, is the shortest length scale in the analysis. The perturbative calculation is self-consistent provided that $\overline{\delta\rho^2(l)}$ remains much smaller than the characteristic density scale $\rho_0^2$, so that
$\overline{\delta\rho^2(l)}/\rho_0^2\ll 1$. Throughout this section we set the bookkeeping parameter $\epsilon=1$.

We evaluate this criterion using the leading-order contribution to the density correlation, $C_1^{(\rho)}$, at which fluid advection has no effect, and the theory coincides with that of a dry active system with quenched bulk disorder \cite{Ro_PRL_2021}. The structure factor exhibits a $q^{-2}$ divergence at small $q$, while the corresponding real-space density correlation varies as $1/r$ in three dimensions [see Eq.~\eqref{3d_rho_c1}] and logarithmically with $r$ in two dimensions [see Eq.~\eqref{2d_rho_c1}]. Substituting these real-space correlations into Eq.~\eqref{density_fluctuation_l}, we obtain for $a \ll l$ \cite{Ro_PRL_2021}
\begin{eqnarray}
    \frac{\overline{\delta\rho^2(l)}}{\rho_0^2} \simeq
\left\{
\begin{array}{ll}
\frac{\mu^2 \chi_{s,o}^2}{2\pi  a\rho_0^2 D^2}, & d =3, \\
\vspace{0.25 cm}
\\
\frac{\mu^2 \chi_{s,o}^2}{\pi\rho_0^2 D^2}\ln{\left(\frac{l}{a}\right)}, & d =2.
\end{array}
\right.\label{density_variance_soln}
\end{eqnarray}
In three dimensions, the variance approaches a finite, \(l\)-independent value for \(l\gg a\). The theory is therefore
self-consistent for sufficiently weak disorder, provided that the right-hand
side of Eq.~\eqref{density_variance_soln} is much smaller than unity and that
the relative advective correction, of order $\chi^{2}/(\gamma^{2}D^{2}\nu)$
[compare Eqs.~\eqref{correlation_1_general}
and~\eqref{3d_density_structure_factor_dry}], is also small.
In two dimensions, by contrast, the variance grows logarithmically with $l$ and
becomes of order unity at
\begin{equation}
l_\star = a \exp\left(\frac{\pi \rho_0^2 D^2}{\mu^2 \chi_{s,o}^2}\right).
\label{l_star}
\end{equation}
Beyond $l_\star$ the density variations are comparable to $\rho_0$, so the
dependence of the obstacle force on the local density, neglected in
Eq.~\eqref{drift-diffusion_equation_intro}, can no longer be ignored.

The second breakdown concerns advection. According to Eq.~\eqref{ratio_2d},
the advective correction is no longer small once
$\ln[1/(q\nu)]\sim\gamma^{2}D^{2}/\chi^{2}$. We define the corresponding
crossover length as
\begin{equation}
l_{\rm adv}=\nu\exp\left(\frac{2\pi\gamma^{2}D^{2}}{\chi^{2}}\right),
\label{l_adv}
\end{equation}
which depends only on $\chi/(\gamma D)$ and is independent of $\chi_{s,o}$ and
$\rho_0$. The two-dimensional problem thus contains two marginal couplings,
each with its own crossover scale: random advection, which must be resummed
beyond $l_{\rm adv}$, and the coupling between density fluctuations and the
disorder forcing, which becomes important beyond $l_\star$. We begin with
advection, which can be treated within
Eq.~\eqref{drift-diffusion_equation_intro}, and then return to the
density--disorder coupling.

\paragraph{Random advection.}
Equation~\eqref{drift-diffusion_equation_intro} is linear in $\rho$, and the
secular logarithms can be resummed by a one-loop momentum-shell
renormalization group (RG) treatment similar to that
of~\cite{Aronovitz_PRA_1984}, as detailed in
Appendix~\ref{app:momentum_shell_rg}. Advection renormalizes the diffusivity
and the source strength by the same factor, giving
\begin{align}\label{SR_full}
S_{R}^{(\rho)}(\mathbf{q}, \mathbf{q'})
\simeq(2\pi)^{2}
\frac{\mu^2\chi_{s,o}^2}{D}
\frac{\delta(\mathbf{q}+\mathbf{q'})}
{q^2\sqrt{D^{2}+\dfrac{\chi^{2}}{2\pi\gamma^{2}}\ln[1/(q\nu)]}},
\end{align}
for $q\nu\ll1$.
Expanding Eq.~\eqref{SR_full} to first order in $\chi^{2}$ reproduces the
perturbative result, Eq.~\eqref{2d_density_structure_factor_dry}. The two
terms under the square root are equal at $q^{-1}=l_{\rm adv}$. For
$q^{-1}\gg l_{\rm adv}$, Eq.~\eqref{SR_full} reduces to
\begin{align}\label{SR_q}
S_{R}^{(\rho)}(\mathbf{q}, \mathbf{q'})
\simeq(2\pi)^{5/2}
\frac{\mu^2\chi_{s,o}^2\gamma}
{\chi D } \frac{\delta(\mathbf{q}+\mathbf{q'})}{q^2\sqrt{\ln[1/(q\nu)]}},
\end{align}
and in real space to
\begin{align}\label{CR_r}
    C^{(\rho)}_{R}(\mathbf{r})\Big|_{d=2} \simeq
\sqrt{\frac{2}{\pi}}\,
\frac{\mu^2 \chi_{s,o}^2 \gamma}{\chi D}
\left[
\sqrt{\ln(L/\nu)}
-
\sqrt{\ln(r/\nu)}
\right],
\end{align}
for $l_{\rm adv} \ll r \ll L$.
The divergence of the structure factor is logarithmically weaker than the
formal $q^{-2}$ prediction, reflecting enhanced mixing by the incompressible
flow.

\paragraph{Density--disorder coupling.}
Equation~\eqref{CR_r} still implies density differences that grow with
separation, as $[\ln(l/\nu)]^{1/2}$, so the neglected coupling between local
density fluctuations and the disorder forcing must eventually be included.

Applying the framework of~\cite{Aronovitz_PRA_1984} to the full problem, we find
that Eq.~\eqref{SR_q} is recovered when the bare disorder forcing is weak
compared with random advection. In the absence of fluid advection,
corresponding to the dry problem, the framework of~\cite{Fisher_1984} instead
yields $S(q)\sim[q^2|\ln q|]^{-1}$ at small wave numbers, with $q$ expressed in
microscopic units. The formal $q^{-2}$ divergence is therefore weakened in both
limits, with exponent $1/2$ when advection dominates and $1$ in the dry case.
The advection-dominated structure factor thus diverges more strongly than the
true dry asymptote, although more weakly than the formal $q^{-2}$ result.

\section{Summary and concluding remarks}\label{sec:summary}

We have investigated how quenched disorder generates correlations in a dilute suspension of active swimmers coupled to an incompressible fluid. Pinned obstacles play two complementary roles. Their local asymmetry rectifies swimmer motion, producing spatially random currents, while their coupling to an external support allows them to exert a net force on the fluid. At coarse-grained scales, the obstacles therefore generate both a quenched random forcing and a mean drag. Previous studies of related systems have represented obstacle effects through a mean friction term \cite{Lushi_PRE_2025, Lushi_PRF_2025}. However, these studies have not examined the role of ratchet-induced quenched monopolar forcing on the fluid, which is central to our work. At large scales, this monopolar forcing dominates over the dipolar disturbances generated by swimming \cite{ Pedley_1992, Lauga_PRL_2016}.

The competition between viscous stresses and drag introduces a hydrodynamic crossover length, \(\nu=\sqrt{\eta/\gamma}\). Below this length, the fluid response is dominated by viscosity; above it, drag dominates. Nevertheless, the large-distance velocity correlations remain algebraic. This persistence of long-ranged correlations follows from incompressibility, whose transverse projection introduces a nonanalytic dependence on wavevector even when the local fluid response is friction-dominated.

The induced flow also modifies the swimmer-density correlations. Because an incompressible flow cannot create density variations from a homogeneous state, the leading density response is generated directly by the obstacle-induced drift and agrees with the corresponding dry result \cite{Ro_PRL_2021}. Fluid advection enters at higher order by redistributing these density variations. Its contribution to the density structure factor is negative, showing that hydrodynamic mixing suppresses disorder-induced fluctuations.

In three dimensions, this mixing changes the amplitude of the large-distance density correlations without changing their leading spatial decay. The perturbative description therefore remains self-consistent at large scales for sufficiently weak disorder. In two dimensions, advection is marginal: its relative contribution grows logarithmically with distance, eventually invalidating fixed-order perturbation theory. A renormalization-group treatment predicts a logarithmic suppression of the density structure factor relative to the leading dry result. When random advection dominates the large-scale flow, the structure factor behaves as
\[
S_{R}^{(\rho)}(q)\sim
\frac{1}{q^2\sqrt{\ln[1/(q\nu)]}}.
\]
The above result neglects the feedback of local swimmer-density fluctuations on the obstacle-induced force, which is marginal in two dimensions. For weak bare obstacle-force disorder, random advection controls the leading logarithmic correction, and the form above remains valid; without advection, this coupling instead gives $S_{R}^{(\rho)}(q)\sim[q^2|\ln q|]^{-1}$ \cite{Aronovitz_PRA_1984, Fisher_1984}.

Our results demonstrate that drag does not eliminate the long-ranged effects of hydrodynamic coupling in disordered active matter. Instead, incompressibility allows disorder-induced flows to remain correlated over large distances and to mix the swimmers in a dimension-dependent manner. Dilute suspensions of swimming microorganisms in porous or obstacle-filled environments provide a natural setting in which to test these predictions \cite{Bhattacharjee_SM_2019, Bhattacharjee_natcomm_2019}. Extending the theory to include steric interactions, concentration-dependent forcing, and collective active stresses will be important for understanding denser and more strongly interacting suspensions.

\vspace{1cm}
\noindent {\bf Acknowledgments -} We thank Ram Adar for critically reading the manuscript. The authors acknowledge financial support from ISF Grant No. 3457/25 and from the NSF–BSF program through NSF Grant No. DMR-2218849 and BSF Grant No. 2022605.

\begin{widetext}
\begin{appendix}
\section*{Appendix}
In these appendices, we outline the detailed derivations of the results presented in this paper.
\section{Disordered friction term $\delta\gamma(\mathbf{r})$ is subdominant to the mean term $\gamma$}\label{sec:friction_scaling}
To check the relevance of the disordered friction term, we first write 
\begin{eqnarray}
\gamma(\mathbf{r}) &=& \gamma + \delta\gamma(\mathbf{r}),\\
    \overline{ \delta\gamma(\mathbf{r}) } &=& 0, \\
    \overline{ \delta\gamma(\mathbf{r}) \delta\gamma(\mathbf{r'}) } &=& \Gamma^{2}\delta(\mathbf{r} - \mathbf{r'}).
    \label{corr_drag}
\end{eqnarray}
 Let us apply the scale transformation $\mathbf{r} \to b \mathbf{r}$, $\mathbf{v}(\mathbf{r}) \to b^{\alpha} \mathbf{v}(\mathbf{r})$, $\mathbf{F}^{(\text{ext})}(\mathbf{r}) \to b^{\beta} \mathbf{F}^{(\text{ext})}(\mathbf{r})$, $\delta \gamma(\mathbf{r}) \to b^{\zeta} \delta\gamma(\mathbf{r})$ and $p(\mathbf{r}) \to b^{\sigma} p(\mathbf{r})$. Eqs.~\eqref{corr_force_2} and \eqref{corr_drag} suggest $\beta=\zeta=-d/2$. Eq.~\eqref{flow_eq_real_intro} can then be written as
\begin{eqnarray}\label{flow_eq_real_scale}
    \eta b^{-2 + \alpha}\nabla^{2} \mathbf{v}(\mathbf{r}) - b^{-1+\sigma}\nabla p(\mathbf{r}) - b^{\alpha}\gamma \mathbf{v}(\mathbf{r}) - b^{\alpha-d/2}\delta\gamma(\mathbf{r}) \mathbf{v}(\mathbf{r})  = -b^{-d/2}\mathbf{F}^{(\text{ext})}(\mathbf{r}).
\end{eqnarray}
The above equation indicates that, for any $d>0$, the disordered contribution is subdominant to the uniform friction term in the large-$b$ limit, so that \(\delta\gamma\) is irrelevant relative to the uniform drag \(\gamma\).

\section {Time-dependent fluctuations in the forcing are subdominant to the stationary contribution}\label{sec:force_time_scaling}
 Since the force terms arise from interactions between the particles and the obstacles, they are inherently time-dependent. Consequently, we expect the forcing to fluctuate around some mean value. To be precise, we consider the forces to have the following form:
\begin{eqnarray}\label{force_decompose_1}
    \mathbf{F}^{(o,s)}(\mathbf{r}, t) = \mathbf{F}^{(o,s)}(\mathbf{r}) + \delta\mathbf{F}^{(o,s)}(\mathbf{r}, t),\\
    \mathbf{F}^{(o,f)}(\mathbf{r}, t) = \mathbf{F}^{(o,f)}(\mathbf{r}) + \delta\mathbf{F}^{(o,f)}(\mathbf{r}, t),
    \label{force_decompose_2}
    \end{eqnarray}
 The first (time-independent) term represents the force arising due to the mean swimmer density, $\rho_0$, whereas the second term accounts for the fluctuations of swimmers. We have shown the stationary components in the main text. We now assume the fluctuating components obey the correlation properties given below:
        \begin{eqnarray}
   \langle \delta F_{\alpha}^{(o,s)}(\mathbf{r}, t) \rangle=\langle \delta F_{\alpha}^{(o,f)}(\mathbf{r}, t) \rangle=0, \label{1} \\
    \langle \delta F_{\alpha}^{(o,s)}(\mathbf{r},t) \delta F_{\beta}^{(o,s)}(\mathbf{r'},t')\rangle = \delta\chi_{o,s}^{2} \delta_{\alpha, \beta} \delta(\mathbf{r}-\mathbf{r'})\delta(t-t'), \\
    \langle \delta F_{\alpha}^{(o,f)}(\mathbf{r},t) \delta F_{\beta}^{(o,f)}(\mathbf{r'},t')\rangle = \delta\chi_{o,f}^{2} \delta_{\alpha, \beta} \delta(\mathbf{r}-\mathbf{r'})\delta(t-t').
\end{eqnarray}
Here the angular brackets indicate the average over histories. The natural next question is whether the time-dependent fluctuations play a significant role, particularly over long timescales. Under the rescaling $t \to t' = bt$, with $b \gg 1$, the time-independent components in Eqs.~\eqref{force_decompose_1} and \eqref{force_decompose_2} remain unchanged, whereas the temporally white fluctuating components scale as $b^{-1/2}$. Thus, at sufficiently large timescales, the time-dependent fluctuations are suppressed relative to the stationary force density fields. We therefore retain only the stationary components of the obstacle-induced forces. 

\section{Real-space velocity correlation}
\label{app:velocity_correlation}

We calculate the real-space correlation corresponding to the velocity
structure factor

\begin{align}
S_{\alpha\beta}^{(v)}(\mathbf q,\mathbf q')
=
(2\pi)^d\frac{\chi^2}{\gamma^2}
\frac{\delta(\mathbf q+\mathbf q')}
     {(1+\nu^2q^2)^2}
P_{\alpha\beta}(\mathbf q),
\label{app_velocity_structure_factor}
\end{align}

where $P_{\alpha\beta}(\mathbf q)$ is the transverse projection operator and is defined as

\begin{align}
P_{\alpha\beta}(\mathbf q)
=
\delta_{\alpha\beta}
-\frac{q_\alpha q_\beta}{q^2}.
\label{app_transverse_projector}
\end{align}

The real-space velocity correlation is obtained by inverse Fourier
transforming the structure factor:
\begin{align}
C_{\alpha\beta}^{(v)}(\mathbf r)
=
\frac{\chi^2}{\gamma^2}
\int\frac{d \mathbf{q}}{(2\pi)^d}
\frac{e^{i\mathbf q\cdot\mathbf r}}
     {(1+\nu^2q^2)^2}
\left(
\delta_{\alpha\beta}
-\frac{q_\alpha q_\beta}{q^2}
\right),
\label{app_velocity_real_space}
\end{align}
Defining
\begin{align}\label{GR_general}
G(r)
&=
\int\frac{d \mathbf{q}}{(2\pi)^d}
\frac{e^{i\mathbf q\cdot\mathbf r}}
     {(1+\nu^2q^2)^2},
\\
H(r)
&=
\int\frac{d \mathbf{q}}{(2\pi)^d}
\frac{e^{i\mathbf q\cdot\mathbf r}}
     {q^2(1+\nu^2q^2)^2},
     \label{HR_general}
\end{align}
we can write
\begin{align}
C_{\alpha\beta}^{(v)}(\mathbf r)
=
\frac{\chi^2}{\gamma^2}
\left[
\delta_{\alpha\beta}G(r)
+
\partial_\alpha\partial_\beta H(r)
\right].
\label{app_velocity_scalar_form}
\end{align}
\subsection{Three dimensions:}
Integrating Eqs.~\eqref{GR_general} and \eqref{HR_general} in three dimensions, we obtain
\begin{align}
G(r)
=
\frac{e^{-r/\nu}}{8\pi\nu^3},
\label{app_G3}
\end{align}
and
\begin{align}
H(r)
=
\frac{1-e^{-r/\nu}}{4\pi r}
-\frac{e^{-r/\nu}}{8\pi\nu}.
\label{app_H3}
\end{align}
We now use them in Eq.~\eqref{app_velocity_scalar_form} to obtain the real-space velocity correlation,
\begin{align}
C_{\alpha\beta}^{(v)}(\mathbf r)
=
\frac{\chi^2}{8\pi\gamma^2\nu^3}
\left[
\Bigg\{ e^{-s}
\left(
1+\frac{1}{s}
+\frac{2}{s^2}
+\frac{2}{s^3}
\right)
-\frac{2}{s^3} \Bigg\}\delta_{\alpha\beta}
+
\Bigg\{\frac{6}{s^3}
-
e^{-s}
\left(
1+\frac{3}{s}
+\frac{6}{s^2}
+\frac{6}{s^3}
\right) \Bigg\}\widehat r_\alpha\widehat r_\beta
\right],
\label{app_velocity_correlation_final_3d}
\end{align}
where $\widehat{\mathbf{r}}=\mathbf{r}/r$ and we have defined the dimensionless variable $s=r/\nu$. Note that the above equation is valid for any $r$, and to obtain the velocity correlation in the wet regime, we use $r \ll \nu$ or $s\ll 1$ in Eq.~\eqref{app_velocity_correlation_final_3d}, while for the dry case, we take the $s \to \infty$ limit. The resulting correlations are shown in the main text in Eqs.~\eqref{vel_correlation_wet_3d} and \eqref{3d_v_corr}, respectively.

\subsection{Two dimensions:}
In two dimensions, $G(r)$ and $H(r)$ take the following forms
\begin{align}
G(r)
=
\frac{sK_1(s)}{4\pi\nu^2},
\end{align}
and 
\begin{align}
H(r)
=
\frac{1}{4\pi}
\left[
-2\ln s-2K_0(s)-sK_1(s)
\right],
\end{align}
where $s=r/\nu$ and $K_n$ is the modified Bessel function of the second kind.
Using Eq.~\eqref{app_velocity_scalar_form}, the two-dimensional correlation is
\begin{align}
C_{\alpha\beta}^{(v)}(\mathbf r)
=
\frac{\chi^2}{4\pi\gamma^2\nu^2}
\left[
\Bigg\{sK_1(s)+K_0(s)
+\frac{2K_1(s)}{s}
-\frac{2}{s^2} \Bigg\}\delta_{\alpha\beta}
+
\Bigg\{\frac{4}{s^2}
-2K_0(s)
-\frac{4K_1(s)}{s}
-sK_1(s) \Bigg\}
\widehat r_\alpha\widehat r_\beta
\right].
\label{app_final_2d_correlation}
\end{align}
We now obtain the velocity correlation in the wet regime by taking the limit $s \ll 1$, and the resulting correlation is shown in the main text in Eq.~\eqref{vel_correlation_wet_2d}. By taking $s \to \infty$, we obtain the correlation in the dry limit, which we show in the main text in Eq.~\eqref{2d_v_corr}.

\section{Calculation of $S^{(\rho)}_{2}(\mathbf{q}, \mathbf{q'})$:\label{sec:app_density_correlation_wet}}
We begin with Eq.~\eqref{correlation_2_general_app3_new} of the main
text, which decomposes the structure factor into low- and
high-\(k\) contributions as follows:
\begin{align}
    S^{(\rho)}_{2}(\mathbf{q}, \mathbf{q}\,') &\simeq -\frac{\pi \mu^2 \chi^2 \chi_{s,o}^2}{\gamma^2 D^{4}}  \frac{\delta(\mathbf{q}+\mathbf{q}\,')}{q^{2}} \left[ \int_{0}^{1/\nu} dk k^{d-3}\phi_{d}\left( \frac{k}{q} \right) + \frac{1}{\nu^4}\int_{1/\nu}^{\infty} dk k^{d-7}\phi_{d}\left( \frac{k}{q} \right)\right], \\
    &= -\frac{\pi \mu^2 \chi^2 \chi_{s,o}^2}{\gamma^2 D^{4}}  \frac{\delta(\mathbf{q}+\mathbf{q}\,')}{q^{2}} \left[ q^{d-2}\int_{0}^{1/q\nu} dz z^{d-3}\phi_{d}\left( z\right) + \frac{q^{d-6}}{\nu^4}\int_{1/q\nu}^{\infty} dz z^{d-7}\phi_{d}\left(z \right)\right], \label{Sq_2_general_appendix_1}\\
    &= -\frac{\pi \mu^2 \chi^2 \chi_{s,o}^2}{\gamma^2 D^{4}}  \frac{\delta(\mathbf{q}+\mathbf{q}\,')}{q^{2}} \left[ I_{<}(q) + I_{>}(q) \right]
     \label{Sq_2_general_appendix}
\end{align}
Note that in Eq.~\eqref{Sq_2_general_appendix_1}, we have introduced the dimensionless variable $z=k/q$. In Eq.~\eqref{Sq_2_general_appendix}, we have defined the low- and high-$k$ contributions as $I_{<}(q)$ and $I_{>}(q)$, respectively, which are defined as
\begin{align}\label{I_small}
    I_{<}(q) &= q^{d-2}\int_{0}^{1/q\nu} dz z^{d-3}\phi_{d}\left( z\right), \\
    I_{>}(q) &=\frac{q^{d-6}}{\nu^4}\int_{1/q\nu}^{\infty} dz z^{d-7}\phi_{d}\left(z \right).
    \label{I_large}
\end{align}
Our next task is to calculate $I_{<}(q)$ and $I_{>}(q)$ in the wet $(q\nu \gg 1)$ and dry $(q \nu \ll 1)$ regimes in two and three dimensions. Note that $\phi_{d}(z)$ is dimension dependent. In two dimensions, it is given by
\begin{align}\label{phi_2}
    \phi_{2}(z) = z^2 \Theta(1-z) + \Theta(z-1).
\end{align}
In three dimensions, $\phi_{3}(z)$ is obtained to be
\begin{align}\label{phi_3}
    \phi_{3}(z) = (1+z^2 ) - \frac{(1-z^2)^2}{2z}\log\left(\frac{1+z}{\vert 1-z \vert} \right).
\end{align}
Notably, $\phi_{3}(z)$ has the following asymptotic behavior:
\begin{eqnarray}
    \phi_{3}\left(z \right) \simeq
\left\{
\begin{array}{ll}
\frac{8}{3}z^{2}, & z \ll 1, \\
\vspace{0.25 cm}
\\
\frac{8}{3}, & z \gg 1.
\end{array}
\right.\label{phiz_limit}
\end{eqnarray}
We verify the above-mentioned limiting behaviors in Fig.~\ref{fig:phizbz4}.
\begin{figure}[h]
    \centering
    \includegraphics[width=0.5\linewidth]{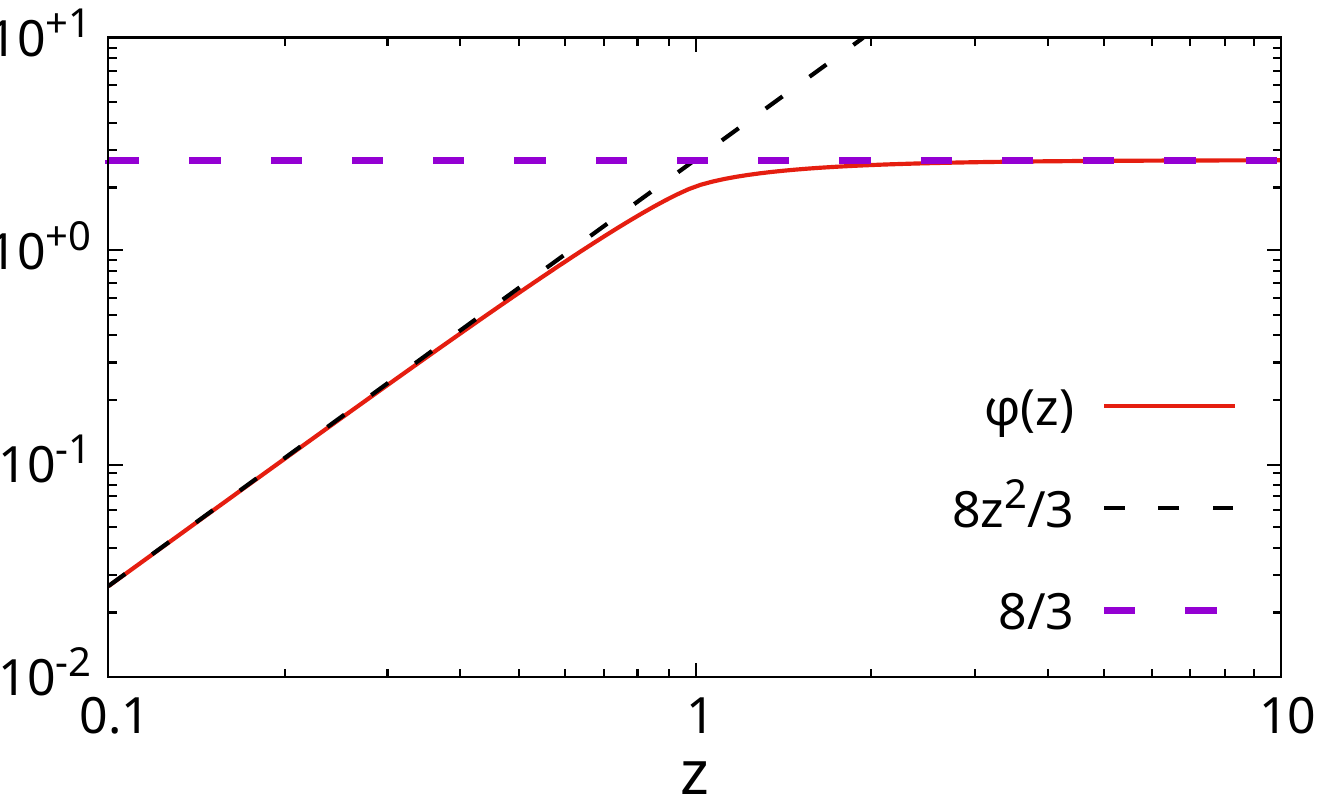}
    \caption{\textit{$\phi_{3}(z)$ and its limiting behaviors in three dimensions.}}
    \label{fig:phizbz4}
\end{figure}

\subsection{Calculation in the wet regime $q\nu \gg 1$:}
The low-momentum contribution is given by
\begin{align}\label{I_small_wet}
    I_{<}(q) &= q^{d-2}\int_{0}^{1/q\nu} dz z^{d-3}\phi_{d}\left( z\right).
    \end{align}
As $q\nu \gg 1$, the above integration runs over small $z \ll 1$. Therefore, we use the small $z$ limiting behavior of $\phi_d(z)$ to obtain $I_{<}(q)$.
For \(z\ll1\), Eq.~\eqref{phi_2} gives \(\phi_2(z)=z^2\) in two dimensions. The resulting low-momentum contribution is then given by
\begin{align}\label{I_small_wet_2d}
    I_{<}(q)\Big|_{d=2}
    &= \int_{0}^{1/q\nu} dz z =\frac{1}{2q^2 \nu^2}.
    \end{align}
Eq.~\eqref{phiz_limit} suggests that $\phi_{3}(z)\simeq 8z^2/3$ in the small $z$ limit in three dimensions $(d=3)$. Using this, we obtain
\begin{align}\label{I_small_wet_3d}
    I_{<}(q)\Big|_{d=3}
    &=\frac{8q}{3} \int_{0}^{1/q\nu} dz z^2 =\frac{8}{9q^2 \nu^3}.
    \end{align}

The high-momentum contribution is given by
\begin{align}
    I_{>}(q) &=\frac{q^{d-6}}{\nu^4}\int_{1/q\nu}^{\infty} dz z^{d-7}\phi_{d}\left(z \right).
\end{align}
As $q\nu \gg 1$, the integral above runs from $1/q\nu \ll 1$ to $\infty$. We now split the limits in the following manner:
\begin{align}
    I_{>}(q) &=\frac{q^{d-6}}{\nu^4} \left[\int_{1/q\nu}^{1} dz z^{d-7}\phi_{d}\left(z \right) + \int_{1}^{\infty} dz z^{d-7}\phi_{d}\left(z \right) \right],
    \label{I_large_wet}
\end{align}
such that the first integral is dominated by small $z$ and the second integral is dominated by large $z$. From Eq.~\eqref{phi_2} we find that $\phi_2(z)=z^2$ for small $z$ and $\phi_2(z)=1$ for large $z$ in two dimensions. Using this in Eq.~\eqref{I_large_wet}, we obtain
\begin{align}
    I_{>}(q)\Big|_{d=2} &=\frac{1}{(q\nu)^4} \left[\int_{1/q\nu}^{1} dz z^{-3} + \int_{1}^{\infty} dz z^{-5}\right], \\
    &=\frac{1}{2q^2 \nu^2} + \mathcal{O}\left( \frac{1}{q^4\nu^4}\right).
    \label{I_large_wet_2d}
\end{align}
We now use the asymptotic limits of $\phi_3(z)$ given in Eq.~\eqref{phiz_limit} which gives \(\phi_3(z)\simeq8z^2/3\) for \(z\ll1\) and \(\phi_3(z)\simeq8/3\) for \(z\gg1\). This yields
\begin{align}
     I_{>}(q)\Big|_{d=3} &=\frac{8}{3q^3\nu^4} \left[\int_{1/q\nu}^{1} dz z^{-2} + \int_{1}^{\infty} dz z^{-4}\right], \\
    &=\frac{8}{3q^2 \nu^3} + \mathcal{O}\left( \frac{1}{q^3\nu^3}\right).
    \label{I_large_wet_3d}  
\end{align}

Using Eqs.~\eqref{I_small_wet_2d}, \eqref{I_large_wet_2d},
\eqref{I_small_wet_3d}, and \eqref{I_large_wet_3d}, we find that the low- and high-momentum contributions exhibit the same asymptotic scaling with $q$ in both dimensions. Their amplitudes are equal in two dimensions, whereas in three dimensions, the amplitude of the high-momentum contribution is three times that of the low-momentum contribution. By substituting the above equations in Eq.~\eqref{Sq_2_general_appendix}, we obtain the structure factor in the wet regime as given by
\begin{align}
\left.
\lim_{q\nu\gg1}S^{(\rho)}_{2}(\mathbf q,\mathbf q')
\right|_{\substack{d=3}}
&\simeq
-\frac{\mu^2\chi^2\chi_{s,o}^2}{\eta^2D^4}
\frac{\delta(\mathbf q+\mathbf q')}{q^4}
\left(\frac{32\pi\nu}{9}\right),
\label{wet_sq2_3d_app}\\
\left.
\lim_{q\nu\gg1}S^{(\rho)}_{2}(\mathbf q,\mathbf q')
\right|_{\substack{d=2}}
&\simeq
-\frac{\mu^2\chi^2\chi_{s,o}^2}{\eta^2D^4}
\frac{\delta(\mathbf q+\mathbf q')}{q^4}
\left(\pi\nu^2\right).
\label{wet_sq2_2d_app}
\end{align}

\subsection{Calculation in the dry regime $q\nu\ll1$:}

The low-momentum contribution is given by
\begin{align}
I_{<}(q)
=
q^{d-2}
\int_{0}^{1/(q\nu)}
dz\,z^{d-3}\phi_d(z).
\label{I_small_dry}
\end{align}
Since $q\nu\ll1$, the upper limit satisfies $1/(q\nu)\gg1$.
We therefore divide the integral into the regions $0<z<1$ and
$1<z<1/(q\nu)$, in which the small- and large-$z$ limits of
$\phi_d(z)$, respectively, can be used:
\begin{align}
I_{<}(q)
=
q^{d-2}
\left[
\int_0^1 dz\,z^{d-3}\phi_d(z)
+
\int_1^{1/(q\nu)}
dz\,z^{d-3}\phi_d(z)
\right].
\label{I_small_dry_split}
\end{align}

In two dimensions, $\phi_2(z)=z^2$ for $z<1$ and
$\phi_2(z)=1$ for $z>1$. Therefore,
\begin{align}
I_{<}(q)\Big|_{d=2}
&=
\int_0^1 dz\,z
+
\int_1^{1/(q\nu)}\frac{dz}{z}
\nonumber\\
&=
\ln\left(\frac{1}{q\nu}\right)+\frac{1}{2}.
\label{I_small_dry_2d}
\end{align}

In three dimensions, we use
$\phi_3(z)\simeq 8z^2/3$ for $z\ll1$ and
$\phi_3(z)\simeq 8/3$ for $z\gg1$. This gives
\begin{align}
I_{<}(q)\Big|_{d=3}
&=
\frac{8q}{3}
\left[
\int_0^1 dz\,z^2
+
\int_1^{1/(q\nu)}dz
\right]
\nonumber\\
&=
\frac{8}{3\nu}
+\mathcal{O}(q).
\label{I_small_dry_3d}
\end{align}

The high-momentum contribution is
\begin{align}
I_{>}(q)
=
\frac{q^{d-6}}{\nu^4}
\int_{1/(q\nu)}^\infty
dz\,z^{d-7}\phi_d(z).
\label{I_large_dry}
\end{align}
Because $1/(q\nu)\gg1$, the entire integration range lies in the
large-$z$ regime. In two dimensions, using
$\phi_2(z)=1$, we obtain
\begin{align}
I_{>}(q)\Big|_{d=2}
&=
\frac{1}{q^4\nu^4}
\int_{1/(q\nu)}^\infty dz\,z^{-5}
\nonumber\\
&=
\frac{1}{4}.
\label{I_large_dry_2d}
\end{align}
Similarly, using $\phi_3(z)\simeq8/3$ in three dimensions gives
\begin{align}
I_{>}(q)\Big|_{d=3}
&=
\frac{8}{3q^3\nu^4}
\int_{1/(q\nu)}^\infty dz\,z^{-4}
\nonumber\\
&=
\frac{8}{9\nu}.
\label{I_large_dry_3d}
\end{align}

Thus, in three dimensions, the low- and high-momentum sectors have
the same asymptotic dependence on $q$, while the amplitude of the
low-momentum contribution is three times that of the high-momentum
contribution:
\begin{align}
I_{<}(q)+I_{>}(q)
\Big|_{d=3}
\simeq
\frac{32}{9\nu}.
\end{align}
In two dimensions, however,
\begin{align}
I_{<}(q)+I_{>}(q)
\Big|_{d=2}
=
\ln\left(\frac{1}{q\nu}\right)+\frac{3}{4},
\end{align}
so that the low-momentum contribution dominates logarithmically as
$q\nu\rightarrow0$.

Substituting these results into
Eq.~\eqref{Sq_2_general_appendix}, we obtain the structure factor in
the dry regime:
\begin{align}
\left.
\lim_{q\nu\ll1}
S^{(\rho)}_{2}(\mathbf q,\mathbf q')
\right|_{\substack{d=3}}
&\simeq
-\frac{\mu^2\chi^2\chi_{s,o}^2}{\gamma^2D^4}
\frac{\delta(\mathbf q+\mathbf q')}{q^2}
\left(\frac{32\pi}{9\nu}\right),
\label{dry_sq2_3d_app}\\
\left.
\lim_{q\nu\ll1}
S^{(\rho)}_{2}(\mathbf q,\mathbf q')
\right|_{\substack{d=2}}
&\simeq
\frac{\pi\mu^2\chi^2\chi_{s,o}^2}{\gamma^2D^4}
\frac{\delta(\mathbf q+\mathbf q')}{q^2}
\ln(q\nu).
\label{dry_sq2_2d_app}
\end{align}
In the last line, only the logarithmically dominant contribution has
been retained. Since $\ln(q\nu)<0$ in the dry regime, the
two-dimensional correction is also negative.

\section{Renormalization group analysis in two dimensions}
\label{app:momentum_shell_rg}

The steady-state density equation in two-dimensional Fourier space is
\begin{equation}
Dq^2\widetilde{\rho}(\mathbf q)
+
iq_\alpha\int \frac{d \mathbf{k}}{(2\pi)^2}
\widetilde v_\alpha(\mathbf q-\mathbf k)
\widetilde{\rho}(\mathbf k)
=
\widetilde\xi(\mathbf q),
\label{app:starting_density_equation}
\end{equation}
where the source satisfies the following properties
\begin{align}
\overline{
\widetilde \xi (\mathbf q)
}
&=
0,
\label{app:source_mean_rg}
\\
\overline{
\widetilde\xi(\mathbf q)
\widetilde\xi(\mathbf q')
}
&=
(2\pi)^2\Delta q^2
\delta(\mathbf q+\mathbf q').
\label{app:source_covariance_rg}
\end{align}
Comparing with Eq.~\eqref{density_1st_order}, the source is
$\widetilde\xi(\mathbf q)=-i\mu\,q_\alpha\widetilde F^{(o,s)}_\alpha(\mathbf q)$,
so that $\Delta=\mu^2\chi_{s,o}^2$. The velocity field is prescribed by the
Brinkman equation and is not affected by the swimmer density, so its
correlator is not renormalized.

We separate the density and source fields into low and shell
modes,
\begin{equation}
\widetilde{\rho}
=
\widetilde{\rho}_{<}
+
\widetilde{\rho}_{>},
\qquad
\widetilde\xi
=
\widetilde\xi_{<}
+
\widetilde\xi_{>},
\end{equation}
where the shell modes $\mathbf{p}$ lie in
\begin{equation}
\Lambda e^{-\delta l}<p<\Lambda.
\label{app:momentum_shell}
\end{equation}
For small external wavevector $q\ll \Lambda e^{-\delta l}$,
Eq.~\eqref{app:starting_density_equation} becomes
\begin{align}
Dq^2\widetilde{\rho}_{<}(\mathbf q)
&+
iq_\alpha\int_{<}\frac{d\mathbf k}{(2\pi)^2}
\widetilde v_\alpha(\mathbf q-\mathbf k)
\widetilde{\rho}_{<}(\mathbf k)
\nonumber\\
&+
iq_\alpha\int_{>} \frac{d\mathbf p}{(2\pi)^2}
\widetilde v_\alpha(\mathbf q-\mathbf p)
\widetilde{\rho}_{>}(\mathbf p)
=
\widetilde\xi_{<}(\mathbf q).
\label{app:slow_density_equation}
\end{align}
Thus the slow mode density depends on the shell density, $\widetilde{\rho}_{>}(\mathbf p)$ which to one-loop order is given by,
\begin{align}
\widetilde{\rho}_{>}(\mathbf p)
\simeq{}&
\frac{\widetilde\xi_{>}(\mathbf p)}
{Dp^2}
\nonumber\\
&-
\frac{ip_\beta}{Dp^2}
\int_{<}\frac{d\mathbf k}{(2\pi)^2}
\widetilde v_\beta(\mathbf p-\mathbf k)
\widetilde{\rho}_{<}(\mathbf k).
\label{app:fast_density_solution}
\end{align}
Here terms containing additional powers of the velocity field generate
higher-loop corrections and have been omitted.

Substituting Eq.~\eqref{app:fast_density_solution} into
Eq.~\eqref{app:slow_density_equation}, we obtain
\begin{align}
Dq^2\widetilde{\rho}_{<}(\mathbf q)
&+
iq_\alpha\int_{<}\frac{d\mathbf k}{(2\pi)^2}
\widetilde v_\alpha(\mathbf q-\mathbf k)
\widetilde{\rho}_{<}(\mathbf k)
\nonumber\\
&+
\int_{<}\frac{d\mathbf k}{(2\pi)^2}
\Sigma(\mathbf q,\mathbf k)
\widetilde{\rho}_{<}(\mathbf k)
=
\widetilde\xi_{<}(\mathbf q)
+
\delta\widetilde\xi(\mathbf q),
\label{app:effective_slow_equation}
\end{align}
where
\begin{equation}
\Sigma(\mathbf q,\mathbf k)
=
\frac{q_\alpha}{D}
\int_{>}\frac{d\mathbf p}{(2\pi)^2}
\frac{p_\beta}{p^2}
\widetilde v_\alpha(\mathbf q-\mathbf p)
\widetilde v_\beta(\mathbf p-\mathbf k)
\label{app:self_energy}
\end{equation}
and
\begin{equation}
\delta\widetilde\xi(\mathbf q)
=
-\frac{iq_\alpha}{D}
\int_{>}\frac{d\mathbf p}{(2\pi)^2}
\frac{
\widetilde v_\alpha(\mathbf q-\mathbf p)
\widetilde\xi_{>}(\mathbf p)
}{p^2}.
\label{app:induced_source}
\end{equation}
The ``self-energy'' in Eq.~\eqref{app:self_energy} renormalizes the
diffusivity, while the variance of the induced source in
Eq.~\eqref{app:induced_source} renormalizes the source strength.

\subsection{Renormalization of the diffusivity}\label{app: sec:D_R}
We first average Eq.~\eqref{app:self_energy} over the eliminated
velocity modes while keeping the retained fields fixed. Using the velocity correlation formula
\begin{align}
\overline{
\widetilde v_\alpha(\mathbf k)
\widetilde v_\beta(\mathbf k')
}
&=
(2\pi)^2\frac{\chi^2}{\gamma^2}
P_{\alpha \beta}(\mathbf k)
\frac{\delta(\mathbf k+\mathbf k')}{(1+\nu^2 k^2)^2},
\label{app:velocity_covariance_rg}
\end{align}
we find,
\begin{equation}
\overline{
\Sigma(\mathbf q,\mathbf k)
}^{\,>}
=
(2\pi)^2\delta(\mathbf q-\mathbf k)
q^2\,\delta D.
\label{app:self_energy_average}
\end{equation}
For $q\ll p$, the transverse projector gives
\begin{equation}
\frac{
q_\alpha P_{\alpha \beta}(\mathbf p)q_\beta
}{q^2}
=
1-
\left(
\widehat{\mathbf q}\cdot\widehat{\mathbf p}
\right)^2
=
\sin^2\theta.
\label{app:transverse_angular_factor}
\end{equation}
The correction to the diffusivity is therefore
\begin{align}
\delta D
&=
\frac{\chi^2}{D\gamma^2}
\int_{\mathrm{shell}}
\frac{d^2p}{(2\pi)^2}
\frac{\sin^2\theta}{p^2(1+\nu^2 p^2)^2}, \nonumber \\
&=\frac{\chi^2}{(2\pi)^2D\gamma^2} \int_{\Lambda e^{-\delta l}}^\Lambda
\frac{dp}{p(1+\nu^2 p^2)^2}\int_0^{2\pi}
d\theta\,\sin^2\theta, \nonumber \\
&\simeq\frac{\chi^2}{4\pi \gamma^2 D} \frac{\delta l}{(1+\nu^2 \Lambda^2)^2},
\label{app:deltaD_integral}
\end{align}
where the last expression retains the leading contribution
in the infinitesimal shell width $\delta l$.

The one-loop flow equations are then obtained by taking $\delta l\to0$,
\begin{equation}
\frac{dD_R(l)}{dl}
=
\frac{\chi^2}
{4\pi\gamma^2D_R(l)(1+\nu^2\Lambda_l^2)^2}.
\label{app:D_flow}
\end{equation}
Here, $\Lambda_l=\Lambda e^{-l}$ is the running
ultraviolet cutoff. We integrate this equation from $l=0$, with $D_R(0)=D$, to $l_q=\ln(\Lambda/q)$, where the running cutoff reaches the external wave number $q$. The renormalized diffusivity satisfies
\begin{align}
D_R^2(q)
=D^2+\frac{\chi^2}{2\pi\gamma^2}
\int_q^\Lambda\frac{dk}{k(1+\nu^2k^2)^2}.
\label{app:DR_integral}
\end{align}
For $q\nu\ll1$ and $\Lambda\nu\gg1$ the integral is $\ln[1/(q\nu)]$ to
leading logarithmic accuracy, so that
\begin{align}
D_R^2(q)\simeq D^2+\frac{\chi^2}{2\pi\gamma^2}\ln\left(\frac{1}{q\nu}\right).
\label{app:DR_log}
\end{align}
As $q\nu\to0$, the logarithmic term dominates, giving
\begin{align}
D_R(q)\simeq
\frac{\chi}{\gamma\sqrt{2\pi}}
\sqrt{\ln\left(\frac{1}{q\nu}\right)}.
\end{align}
\subsection{Renormalization of the source strength}\label{app: sec:Delta_R}
The induced source in Eq.~\eqref{app:induced_source} has zero mean, $\overline{
\delta\widetilde\xi(\mathbf q)
}^{\,>}
=0$ with a non-zero variance. The source $\xi$ selects the longitudinal component of the obstacle force, whereas incompressibility projects the velocity onto its transverse component. Consequently, the velocity and source fields are
independent, and their averages factorize. Using
Eqs.~\eqref{app:velocity_covariance_rg} and
\eqref{app:source_covariance_rg}, and retaining the leading term for
$q\ll p$, we obtain
\begin{align}
\overline{
\delta\widetilde\xi(\mathbf q)
\delta\widetilde\xi(\mathbf q')
}^{\,>}
={}&
(2\pi)^2
\delta(\mathbf q+\mathbf q')
q^2
\frac{\chi^2\Delta}{\gamma^2 D^2}
\int_{\mathrm{shell}}
\frac{d^2p}{(2\pi)^2}
\frac{\sin^2\theta}{p^2 (1+\nu^2 p^2)^2}.
\label{app:induced_source_variance}
\end{align}

Since the covariance of the effective source has the form
\begin{equation}
\overline{
\widetilde\xi_R(\mathbf q)
\widetilde\xi_R(\mathbf q')
}
=
(2\pi)^2
\left(\Delta+\delta\Delta\right)
q^2
\delta(\mathbf q+\mathbf q'),
\end{equation}
Eq.~\eqref{app:induced_source_variance} gives
\begin{align}
\delta\Delta
&=
\frac{\chi^2\Delta}{\gamma^2D^2}
\int_{\mathrm{shell}}
\frac{d^2p}{(2\pi)^2}
\frac{\sin^2\theta}{p^2 (1+\nu^2 p^2)^2}, \nonumber \\
&=  \frac{\chi^2\Delta}{4\pi \gamma^2 D^2} \frac{\delta l}{(1+\nu^2 \Lambda^2)^2},
\label{app:deltaDelta_integral}
\end{align}
where the last expression retains the leading contribution
in the infinitesimal shell width $\delta l$.

Repeating this procedure and taking $\delta l\to0$,
we obtain the one-loop flow equation
\begin{equation}
\frac{d\Delta_R(l)}{dl}
=
\frac{\chi^2\Delta_R(l)}
{4\pi \gamma^2 D_R(l)^2(1+\nu^2\Lambda_l^2)^2}.
\label{app:Delta_flow}
\end{equation}
Here, $\Lambda_l=\Lambda e^{-l}$ is the running
ultraviolet cutoff. By using the flow equations \eqref{app:Delta_flow} and \eqref{app:D_flow}, we can write
\begin{align}
   \frac{1}{\Delta_{R}(l)} \frac{d\Delta_R(l)}{dl} = \frac{1}{D_{R}(l)}\frac{d D_R(l)}{dl}.
\end{align}
This implies that 
\begin{align}
\Delta_R(q)=\frac{\Delta}{D}D_R(q).
\end{align}
\subsection{Solution of structure factor}\label{app: sec:Sq}
We now evaluate the density correlation to leading order in the remaining long-wavelength disorder, using the renormalized parameters $D_R(q)$ and $\Delta_R(q)$. Note that due to the incompressibility, the advective term does not contribute at leading order in disorder, while advection of the induced density inhomogeneity enters only at higher order in the remaining disorder. The leading order response therefore satisfies
\begin{align}
D_R(q)q^2\widetilde{\rho}(\mathbf q)
=\widetilde{\xi}_R(\mathbf q),
\end{align}
where the effective source has zero mean and covariance
\begin{align}
\overline{\widetilde{\xi}_R(\mathbf q)
\widetilde{\xi}_R(\mathbf q')}
=(2\pi)^2q^2\Delta_R(q)\delta(\mathbf q+\mathbf q').
\end{align}
The resulting density structure factor,
$S^{(\rho)}_R(\mathbf q,\mathbf q')=(2\pi)^2\delta(\mathbf q+\mathbf q')\,S^{(\rho)}(q)$,
is given by
\begin{align}
S^{(\rho)}(q)
&\simeq \frac{\Delta_R(q)}{D_R^2(q)q^2}
=\frac{\Delta}{D\,D_R(q)q^2}
=\frac{\Delta}{D\,q^2\sqrt{D^{2}+\dfrac{\chi^{2}}{2\pi\gamma^{2}}\ln[1/(q\nu)]}},
\nonumber\\
&\simeq
\frac{\sqrt{2\pi}\,\gamma\Delta}
{\chi D\,q^2\sqrt{\ln[1/(q\nu)]}},
\label{app:S_final}
\end{align}
where the third expression uses Eq.~\eqref{app:DR_log} and the last holds
asymptotically as $q\nu\to0$. With $\Delta=\mu^2\chi_{s,o}^2$ these are
Eqs.~\eqref{SR_full} and~\eqref{SR_q} of the main text. Thus, in two
dimensions, the density structure factor diverges
as $[q^2\sqrt{-\ln(q\nu)}]^{-1}$ at small $q$, more weakly
than the $1/q^2$ divergence found in three dimensions.
\end{appendix}
\end{widetext}

\bibliographystyle{unsrt}
\bibliography{reference}
\end{document}